\documentclass[hidelinks,onefignum,onetabnum]{siamart250211}

\usepackage{amsfonts}
\usepackage{graphicx}
\usepackage{epstopdf}
\usepackage{algorithmic}
\ifpdf
  \DeclareGraphicsExtensions{.eps,.pdf,.png,.jpg}
\else
  \DeclareGraphicsExtensions{.eps}
\fi

\usepackage{amsmath}
\usepackage{amssymb}
\usepackage{wrapfig}
\usepackage{tikz}
\usetikzlibrary{shapes.geometric}
\usepackage{color}
\usepackage[dvipsnames]{xcolor}
\usepackage{listings}
\usepackage{cancel}

\newcommand{\R}{\mathbb R}
\newcommand{\X}{{\mathbf x}}
\newcommand{\Y}{{\mathbf y}}
\newcommand{\Z}{{\mathbf z}}
\newcommand{\V}{{\mathbf v}}
\newcommand{\inc}{\mathrel{+}=}
\newcommand{\ERT}{{\textsc{Wct}}}
\newcommand{\Equation}{{\textsc{Eqn.}}}
\newcommand{\Figure}{{\textsc{Fig.}}}
\newcommand{\Section}{{\textsc{Sec.}}}

\newcommand{\Listing}{{\textsc{Listing}}}

\allowdisplaybreaks
\begin{document}

\title{Nested Algorithmic Differentiation Revisited}
\author{Uwe Naumann\thanks{corresponding author: \email{naumann@stce.rwth-aachen.de}} \and Cheng Lee\thanks{both: Software and Tools for Computational Engineering, RWTH Aachen University, Germany. Lee developed the \LaTeX\ formula generator.}}

\date{}

\maketitle

\begin{abstract} 
	Differentiation is recursive: The derivative of order $k+1$ of a 
	multivariate vector function $F : \R^n \rightarrow \R^m$ with respect 
	to its vector argument is the derivative of its 
	$k$-th derivative, provided that the latter is differentiable. 
	The differentiation of differentiable implementations of $F$ 
	(differentiable programs) can be automated by
	Algorithmic Differentiation (AD). If the resulting derivative program 
	is differentiable, then the reapplication of AD yields a second 
	derivative program. Application of AD to the latter results in a third derivative program, etc. 

	Standard AD comes in two flavors, commonly referred to as tangent 
	(also: forward) and adjoint (also: backward) AD. Software tools for
	AD follow either of two paradigms, source transformation (ST; targeting different levels of the compilation hierarchy, ranging from high-level programming languages to machine code) or 
	operator overloading (OO; for example, supported by various programming languages, including C++ and Fortran), with hybrid approaches 
	often employed
	in practice. 
	Solutions based on OO substitute a custom AD type for the
	floating-point type of the relevant subset of the program variables.
	Conceptually, nesting of AD types yields second- and higher-order 
	tangents and adjoints. Modern OO-AD tools for 
	programming languages that offer type genericity through 
	template programming, as in C++, should offer this feature; 
	many do. Thus, the generation of derivative programs of arbitrary 
	order featuring arbitrary combinations of tangent and adjoint AD 
	becomes essentially straightforward. This observation calls for a 
	rigorous formalization of nested AD with an associated notation, 
	which, to the best of our knowledge, is still missing.

	Consequently, the contributions of this article can be summarized as follows. It proposes
	(1) a concise notation for algorithmic derivatives of conceptually unlimited order 
	obtained by arbitrary combinations of tangent and adjoint AD applied
		to $F$;
	(2) rules for the symbolic derivation of higher-order tangent and adjoint 
versions of $F$. It formally proves their correctness.

A simplified variant of Griewank's Lighthouse example serves as the basis 
	for illustration. We
provide open-source versions of
	(1) a \LaTeX~formula generator for higher-order tangent and adjoint versions of $F;$
	(2) an OO-AD tool allowing for higher derivatives
of the given implementation of the Lighthouse example in C++ to be generated 
through arbitrary combinations of tangent and adjoint AD. Their use for the
accumulation of first and higher derivative tensors is illustrated. 
The accompanying material is publicly available.
All numerical results can thus be reproduced.
\end{abstract}

\section{Motivation and Introduction} 
What happens when you apply tangent or adjoint Algorithmic Differentiation (AD) 
\cite{Griewank2008EDP,Naumann2012TAo}
to the results of
(repeated) applications of tangent or adjoint AD to a {\em differentiable
subprogram}
$$
F : \R^n \rightarrow \R^m : \quad \Y=F(\X) 
$$
with unaliased\footnote{Inputs and outputs are stored in disjoint memory. Inputs are not overwritten by $F.$} 
inputs $\X=(x_i) \in \R^n$ and outputs $\Y=(y_j) \in \R^m?$ This article aims to formalize
this recursion. The notation $\R$ for the real numbers is used to refer to 
corresponding floating-point formats during the actual evaluation of $F$ (and 
of its derivatives) on a computer.

To ensure the generality of the arguments to be presented in the following,
differentiable subprograms are assumed to be embedded in enclosing programs.
First and higher derivatives of the subprograms are computed in the context of
AD tasks performed on the enclosing program. For example, $F$ might implement the
inner objective function in the context of a bi-level optimization problem to 
be solved by a derivative-based numerical algorithm. Derivatives of the outer 
problem yield higher derivatives of the inner objective. For example, the 
use of
second-order methods at both levels triggers the computation of fourth 
derivatives of the inner objective. 

AD has been the subject of active research and development for several decades.
The evolution of both the theory and software technology is documented alongside
an ever-growing range of application domains by the
proceedings of eight dedicated international conferences \cite{
	Berz1996CDT,
	Bischof2008AiA,
	Bucker2006ADA,
	Bucker2026Pot,
	Christianson2018Sio,
	Corliss2002ADo,
	Forth2012RAi,
	Griewank1991ADo}. Links to 
related events, 
research groups, and software development efforts are collected on the 
community's
web portal {\tt www.autodiff.org}. More recent progress in machine learning 
methods has led to renewed interest among a broader audience with a
particular focus on adjoint AD in the form of {\em backpropagation} and
higher-order variants thereof \cite{Baydin2015AutomaticDI}; see, for example, \cite{Werbos2006BDi} for
an earlier survey of AD methods in ML.

This article is organized as follows: The remainder of this first section recalls crucial prerequisites from state-of-the-art AD and introduces the prototype
C++ template library {\tt ad.h} to be used to illustrate the upcoming material. Section~\ref{sec:2} investigates the four variants of second-order derivative 
programs obtained by recursively combining tangent and adjoint AD. 
Both scalar and vector modes are discussed in detail. Redundancy of vectorization 
under adjoint AD is established. The potential for the exploitation of symmetry of the Hessian tensor is explored alongside comments on compression methods
in the case of sparsity.
Induction over the order of differentiation yields rewrite rules for 
the derivation of derivative programs of order $k+1$ 
through application of tangent and adjoint AD to a given 
$k$-th derivative program. Both results are proven in Section~\ref{sec:3}.
Section~\ref{sec:4} provides pointers to the software provided with this
article before drawing conclusions in
Section~\ref{sec:5}. Appendix~\ref{app:2} lists documented drivers for 
computing second derivatives using {\tt ad.h}. A fourth derivative program 
obtained in tangent of adjoint of tangent of adjoint mode is the subject of
Appendix~\ref{app:4}.

\subsection{Differentiable Programs}

To illustrate the concepts discussed in this article, we use a slightly modified C++ version of Griewank's Lighthouse example \cite{Griewank2008EDP}.
\begin{lstlisting}
template <typename T>
void F(const X_t<T>& x, Y_t<T>& y) {
  T v=tan(x(1)*x(2));
  y(0)=v/(x(0)-v);
  y(1)=y(0)*x(0);
}
\end{lstlisting}
It implements a differentiable function $F,$ which maps open subsets of $\R^3$ to $\R^2,$ as a differentiable program (also: the {\em primal} program).
The C++ template mechanism facilitates floating-point type genericity.
Nested AD results 
in repeated augmentation with arguments referencing corresponding first and 
higher derivatives. For clarity of the notation and associated implementation,
we choose to pass both inputs and outputs by reference. Inputs are prevented 
from being overwritten by $F$ as indicated by the keyword \lstinline{const}.

\subsection{Chain Rule of Differentiation} \label{sec:cr1}

Mathematically, AD amounts to the application of the {\em chain rule of 
differentiation} to a set of {\em elemental functions}\footnote{Elemental functions can be as simple as the built-in 
arithmetic operations (addition, multiplication, ...) and differentiable 
intrinsic functions (sine, exponential, ...). They extend to less simple 
operations, ranging from basic linear 
algebra subprograms \cite{Giles2008CMD} to solvers for nonlinear programs 
\cite{Naumann2015NLS}, and further, more complex, {\em fat elementals}.}
with known derivatives up to the required order. The application of this 
relatively simple methodology to large differentiable programs yields a number
of conceptual as well as technical challenges rooted primarily in the area
of computer science. Advanced aspects related, for example, to 
non-differentiability \cite{Griewank2013Osp,Khan2013Eae} and/or
the relaxation of derivatives \cite{Kichler2024TSP} add further complication to 
real-world scenarios.  Let 
\begin{wrapfigure}[13]{r}{6cm}
\hfill
\begin{tikzpicture}[scale=1,transform shape]
\begin{pgfscope}
        \node (x) at (2,0) {$\X \in \R^{n}$};
        \node (G) at (0,2) {$\Z \in \R^{p}~[G]$};
        \node (H) at (2,4) {$\Y \in \R^m~[H]$};
\end{pgfscope}
\begin{scope}[-latex]
        \draw (x) -- (G) node[midway,left, yshift=-1mm] {\color{blue} $\frac{d G}{d \X} \in \R^{p \times n}$};
        \draw (x) -- (H) node[midway,right] {\color{blue} $\frac{\partial H}{\partial \X} \in \R^{m \times n}$};
        \draw (G) -- (H) node[midway,left] {\color{blue} $\frac{\partial H}{\partial \Z} \in \R^{m \times p}$};
\end{scope}
\end{tikzpicture}
\caption{Chain Rule} \label{fig:cr1}
\end{wrapfigure}
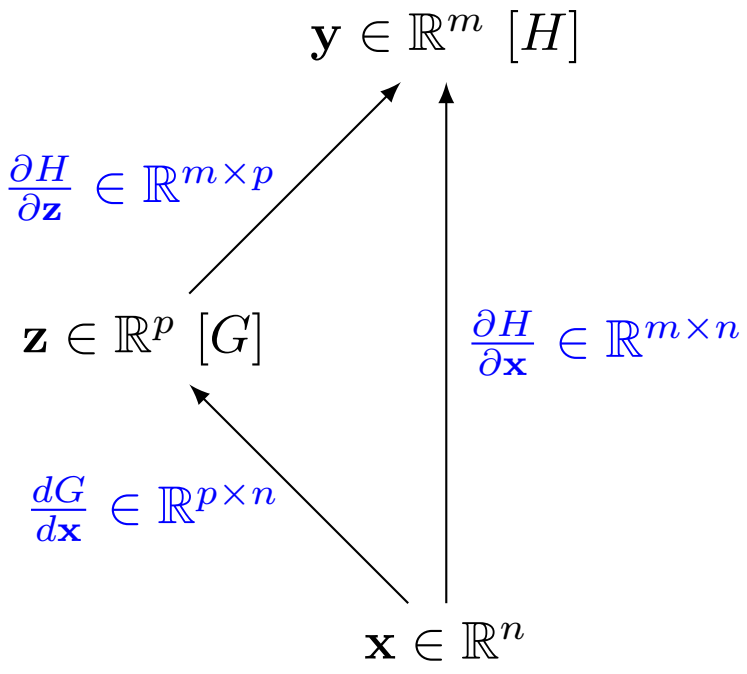
$$
F : \R^n \rightarrow \R^m : \quad \Y=F(\X) =H(\underset{\Z \in \R^p}{\underbrace{G(\X)}},\X) \; .
$$
The chain rule states that $F$ is differentiable with respect to (hereafter abbreviated as ''wrt.'') $\X$ with 
Jacobian 
$$
F' \equiv \left ( \frac{d y_j}{d x_i} \right ) \in \R^{m \times n} \; ,
$$
if 
$G$ is differentiable wrt. $\X$ with 
Jacobian 
$$
G' \equiv \left ( \frac{d z_k}{d x_i} \right ) \in \R^{p \times n} 
$$
and if
$H$ is differentiable wrt. $\begin{pmatrix} \Z \\ \X \end{pmatrix} \in \R^{p+n}$ with Jacobian
$$
H' \equiv \begin{pmatrix} \frac{\partial y_j}{\partial z_k} &
\frac{\partial y_j}{\partial x_i} \end{pmatrix}
\in \R^{m \times (p + n)} \; .
$$
The Jacobian of $F$ is given by
\begin{equation} \label{eqn:cr1}
F' = \frac{d F}{d \X} = \frac{\partial H}{\partial \Z} \cdot \frac{d G}{d \X} + \frac{\partial H}{\partial \X} \; .
\end{equation}
It depends on $\X$ unless $F$ is affine.
We use the prefix $\partial$ to denote partial derivatives as opposed to total 
derivatives marked by the prefix $d.$
A graphical illustration of the chain rule is shown in \Figure~\ref{fig:cr1}, where (partial) derivatives of $G$ and $H$ are attached to edges that represent
the corresponding data dependences. The chain rule amounts to the sum of 
products of edge labels along paths from $\X$ to $\Y;$ see also \Section~\ref{ssec:cr2}. 

\subsection{First Derivative Programs} 

The first derivative modes of AD represent the baseline for the derivation 
of second and higher derivative modes. We distinguish between {\em tangent} and 
{\em adjoint} programs obtained by application of the respective mode of 
AD to the given primal differentiable program. Essential details are recalled 
in \Section~\ref{ssec:t} and \Section~\ref{ssec:a} together with a simple C++ reference
implementation, which allows for differentiated programs of arbitrary order 
to be generated automatically for the features required by the 
Lighthouse example.

\subsubsection{Tangents} \label{ssec:t}

The {\em scalar tangent program}
$$
f^{(1)} : \R^n \times \R^n \rightarrow \R^m \times \R^m : \begin{pmatrix}
\Y \\ \Y^{(1)} \end{pmatrix} = f^{(1)}(\X,\X^{(1)})
$$
augments the computation of the result $\Y$ of the differentiable 
program $F$ at the argument $\X$ with the computation of the scalar tangent
$\Y^{(1)}$
as
\begin{equation} \label{eqn:ts}
\begin{split}
\Y_j&=F(\X_i) \\
\Y^{(1)}_{j}&= F'_{j,i_1} \cdot \X^{(1)}_{i_1} 
\end{split}
\end{equation}
for given $\X$ and $\X^{(1)}.$
The term {\em scalar} refers to the fact that individual entries of the vectors 
$\X^{(1)}$ and $\Y^{(1)}$ are scalars.
We use index notation for a precise description of tensor operations.\footnote{The actual value of index notation will become apparent when dealing with second and 
higher derivative models, and hence with higher derivative tensors, from \Section~\ref{sec:2} onwards.} 
Shared indices on the right-hand side that do not occur on the left-hand side yield inner products over the respective dimensions, for example,
for 
$F'_{j,i_1}=(f'_{j,i_1}) \in \R^{m \times n},$ $\X^{(1)}_{i_1}=(x^{(1)}_{i_1}) \in \R^n$ and $\Y^{(1)}_{j}=(y^{(1)}_{j}) \in \R^m,$ 
$$
y^{(1)}_{j}= \sum_{i_1 = 0}^{n-1} f'_{j,i_1} \cdot x^{(1)}_{i_1} \;\; \text{for}~j=0,\ldots,m-1.
$$
The range index is 
denoted by $j=0,\ldots,m-1.$ The domain index $i_\omega=0,\ldots,n-1$ is 
subindexed by the order of differentiation $\omega=1,2,\ldots.$
Given a scalar tangent program, a dense Jacobian can be accumulated by letting $\X^{(1)}$ 
range over the standard unit vectors in $\R^n.$ 

In the following, column vectors are denoted by bold lowercase letters, for example,
$\X \in \R^n$ and $\Y^{(1)} \in \R^m.$
Non-bold uppercase letters denote tensors, including matrices and row vectors, for example, $F' \in \R^{m \times n}$.
Non-bold lowercase letters are used to denote scalars, including the scalar entries of vectors, matrices and higher-dimensional tensors, for example, $x_i \in \R$ in $\X=(x_i)$ 
as well as $f'_{j,i} \in \R$ in 
$F'=(f'_{j,i}).$

Let $\ERT(F)$ denote the wall-clock time of the differentiable program 
$F.$ The wall-clock time of an evaluation of the scalar tangent program is of the same order.
Typically, $\ERT(f^{(1)}) \approx 2 \cdot \ERT(F).$ 
Hence, the wall-clock time of Jacobian accumulation can be estimated as $\ERT(F')={\mathcal O}(n \cdot \ERT(F)).$
Potential sparsity of $F'$ can and 
should be exploited \cite{Gebremedhin2005WCI}.
Further reductions in wall-clock time can be expected from the 
exploitation of inherent parallelism of the individual Jacobian-vector products \cite{Fischer1990AdP}.

Scalar tangent AD applies \Equation~(\ref{eqn:ts}) to all elemental 
function
evaluations performed by the given differentiable program, yielding 
$f^{(1)}$ as an immediate consequence of the chain rule of differentiation;
see \cite{Griewank2008EDP,Naumann2012TAo} for details. For example,
$y=x \cdot \sin(x)$ amounts to a sequence of evaluations of elemental functions
as $v=\sin(x);$ $y=x \cdot v,$ which is augmented with 
$v^{(1)}=\cos(x) \cdot x^{(1)};$ $y^{(1)}=v \cdot x^{(1)} + x \cdot v^{(1)}.$ 
Further optimization is possible. For example,
$y^{(1)}=(v + x \cdot \cos(x)) \cdot x^{(1)}$ saves one scalar multiplication.
The resulting combinatorial optimization problem is known to be NP-hard \cite{Naumann2008OJA}.

The {\em vector tangent program} 
$$
F^{(1)} : \R^n \times \R^{n \times n^{(1)}} \rightarrow \R^m \times \R^{m \times n^{(1)}}: \begin{pmatrix}
\Y \\ Y^{(1)} \end{pmatrix} = F^{(1)}(\X,X^{(1)})
$$
augments the primal program $F$
with the computation of 
$Y^{(1)}$
as
\begin{equation} \label{eqn:tv}
\begin{split}
\Y_j&=F(\X_i) \\
Y^{(1)}_{j,\nu_1}&= F'_{j,i_1} \cdot X^{(1)}_{i_1,\nu_1} \; .
\end{split}
\end{equation}
$n^{(1)}>0$ scalar tangents are evaluated concurrently.
Given $F^{(1)},$ a dense Jacobian can be accumulated by setting $X^{(1)}$ 
equal to the identity $I_n \in \R^{n \times n}.$ 
The order of the wall-clock time of Jacobian accumulation remains unchanged.
Still, the performance of vector tangent mode can be expected
to be superior to that of scalar tangent mode, due to reuse of the derivatives 
of the elemental functions in combination with vector computer arithmetic.
For example, in 
\begin{align*}
	y&=x \cdot \sin(x) \\
	Y^{(1)}_{0,\nu_1}&=(\sin(x) + x \cdot \cos(x)) \cdot X^{(1)}_{0,\nu_1}
\end{align*}
the value of $\sin(x)+x \cdot \cos(x)$ is evaluated once and
used to scale all $n^{(1)}$ entries of $X^{(1)}_{0,\nu_1}.$
Further reductions in wall-clock time can be expected from obvious
vectorization and parallelization. Again, sparsity of $F'$ can and should be exploited.

Our proof-of-concept implementation comes as a single C++\footnote{Compilation under the C++20 standard is required due to the use of simple {\em concepts}.} header file named
\verb!ad.h!. The C++ template library for linear algebra Eigen\footnote{https://libeigen.gitlab.io/} provides the necessary vector and matrix types. 
Implementations of the various nested AD modes compute derivative tensors
of arbitrary order.\footnote{Without loss of generality, we present examples 
of up to fourth order.} They include an implementation of the 
Lighthouse example from \verb!F.h! alongside \verb!ad.h!, followed by a 
driver subprogram implementing the extraction of the desired derivative.
Note that the sole purpose of \verb!ad.h! is the illustration of the concepts 
of this article. Consequently, its scope is very limited, and it is not
intended to compete with general-purpose AD software tools for C++ such as 
CoDiPack \cite{Sagebaum2019HPD}, dco/c++ \cite{AIB-2016-08}, and others.\footnote{Refer to {\tt www.autodiff.org} for links to other AD tool development efforts.}

The following program computes the Jacobian of the Lighthouse example in
vector tangent mode.
\begin{lstlisting}[label=lst:vt]
#include "F.h"
#include "ad.h"

// abbreviation for tangent type
template<typename T, int size=1>
using T_t=ad::tangent_t<T,size>;

template<typename T>
void F_x(const X_t<T>& x_values, Y_X_t<T>& y_x) {
  // activate x and y
  X_t<T_t<T,n>> x; Y_t<T_t<T,n>> y;
  for (int i=0;i<n;++i) {
    // set x
    x(i).value()=x_values(i);
    // set X^{(1)}
    x(i).tangent(i)=1;
  }
  // run overloaded F
  F(x,y);
  // extract Jacobian from Y^{(1)}
  for (int j=0;j<m;++j) 
    for (int i=0;i<n;++i) 
      y_x(j)(i)=y(j).tangent(i);
}	
\end{lstlisting}
\begin{figure}
	\includegraphics[width=\textwidth]{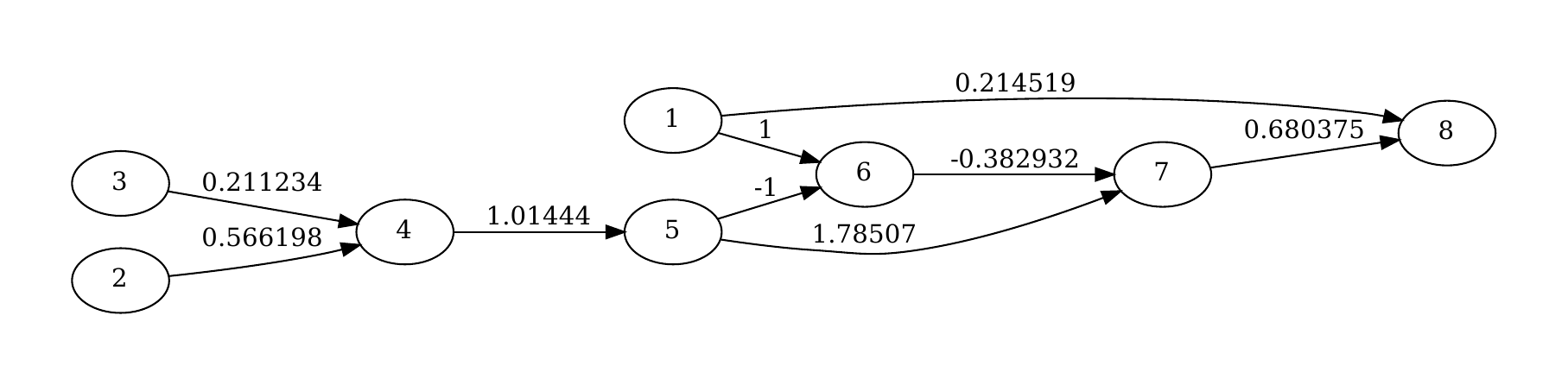}
	\caption{Visualization of the directed acyclic data dependence graph of the Lighthouse example.} \label{fig:lighthouse_dag}
\end{figure}
The tangent type \lstinline{ad::tangent_t<T,size>} defined in \lstinline{ad.h} 
and abbreviated in lines 5--6 combines a value of 
generic type \lstinline{T} with a vector of length \lstinline{size} (defaulting to \lstinline{1}, that is, scalar mode) of 
tangents of type \lstinline{T}. Active \cite{Hascoet2005TBR} program variables
with potentially nonvanishing tangents are declared accordingly in line 11.
All components of \lstinline{x} are initialized in lines 12--17.
Overloaded versions of the elemental functions, 
for example, \lstinline{*} and \lstinline{tan},
are called to implement \Equation~(\ref{eqn:tv}) when running the appropriate instance of \lstinline{F} in line 19.
The Jacobian is extracted from the tangent components of \lstinline{y} in lines 21--23.
Correctness of the propagation
of the resulting directional derivatives is ensured by the chain rule of 
differentiation.
\Figure~\ref{fig:lighthouse_dag} shows the (directed acyclic) data flow graph
of an evaluation of the Lighthouse example  
at 
\begin{center}
\lstinline{x=}$($\lstinline{0.680375 0.211234 0.566198}$)^T.$ 
\end{center}
	Edges are labeled with 
the numerical values of the 
partial derivatives of the elemental function corresponding to their 
targets wrt. the variable represented by their source. For example,
vertex 4 corresponds to the product of \lstinline{x[1]} (vertex 2) and 
\lstinline{x[2]} (vertex 3) yielding partial derivatives equal to \lstinline{x[2]=0.566198} labeling edge (2,4) and \lstinline{x[1]=0.211234} labeling
edge (3,4). The graph can be visualized in adjoint mode as shown in the next section.

We use Clang\footnote{clang.llvm.org} to compile the source 
in \verb!t.cpp! into the executable \verb!t.exe! as
\begin{center}
\verb!clang++ -std=c++20 -I$(EIGEN) -I$(AD) t.cpp -o t.exe  .! 
\end{center}
The Eigen and AD headers are assumed to be present in the subdirectories
referred to by the variables \verb!EIGEN! and \verb!AD!, respectively.
Run the executable to reproduce the Jacobian
$$
\small
\begin{pmatrix}
\texttt{-0.38293} &  \texttt{1.2452} & \texttt{0.46457} \\
\texttt{-0.046018} &  \texttt{0.84724} &  \texttt{0.31608}
\end{pmatrix}
$$
at the given \lstinline{x}. 

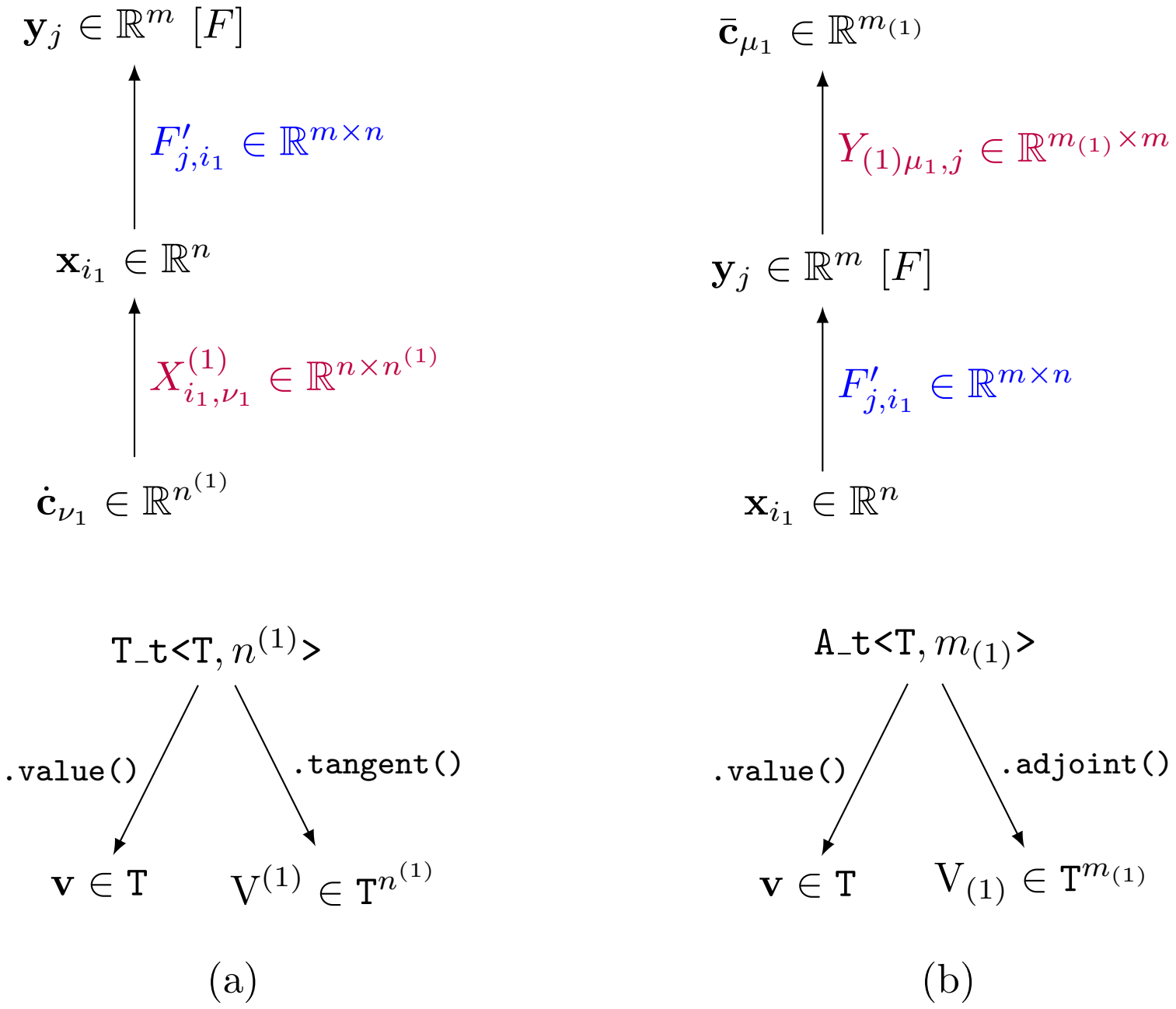
\begin{figure}
	\centering
\begin{tabular}{cp{1cm}c}
\begin{tikzpicture}[scale=1,transform shape]
\begin{pgfscope}
\node (s) at (0,0) {$\dot{\bf c}_{\nu_1} \in \R^{n^{(1)}}$};
\node (x) at (0,2) {$\X_{i_1} \in \R^n$};
\node (y) at (0,4) {$\Y_j \in \R^{m}~[F]$};
\end{pgfscope}
\begin{scope}[-latex]
	\draw (s) -- (x) node[midway,right] {\color{purple}$X^{(1)}_{i_1,\nu_1} \in \R^{n \times n^{(1)}}$};
	\draw (x) -- (y) node[midway,right] {\color{blue}$F'_{j,i_1} \in \R^{m \times n}$};
\end{scope}
\end{tikzpicture} & &
\begin{tikzpicture}[scale=1,transform shape]
\begin{pgfscope}
\node (x) at (0,2) {$\X_{i_1} \in \R^n$};
\node (y) at (0,4) {$\Y_j \in \R^{m}~[F]$};
\node (s) at (0,6) {$\bar{\bf c}_{\mu_1} \in \R^{m_{(1)}}$};
\end{pgfscope}
\begin{scope}[-latex]
	\draw (x) -- (y) node[midway,right] {\color{blue}$F'_{j,i_1} \in \R^{m \times n}$};
	\draw (y) -- (s) node[midway,right] {\color{purple}$Y_{(1)\mu_1,j} \in \R^{m_{(1)} \times m}$};
\end{scope}
\end{tikzpicture}
\vspace{5mm} \\
\begin{tikzpicture}
  \begin{pgfscope}
          \node (1) at (1,2) {$\texttt{T\_t<}\texttt{T},n^{(1)}\texttt{>}$};
    \node (2) at (0,0) {$\V \in \texttt{T}$};
          \node (3) at (2,0) {$\text{V}^{(1)} \in \texttt{T}^{n^{(1)}}$};
  \end{pgfscope}
  \begin{scope}[-latex]
          \draw (1) -- (2) node[midway,left] {\tt \footnotesize .value()};
          \draw (1) -- (3) node[midway,right] {\tt \footnotesize .tangent()};
  \end{scope}
\end{tikzpicture} & &
\begin{tikzpicture}
  \begin{pgfscope}
          \node (1) at (1,2) {$\texttt{A\_t<}\texttt{T},m_{(1)}\texttt{>}$};
    \node (2) at (0,0) {$\V \in \texttt{T}$};
          \node (3) at (2,0) {$\text{V}_{(1)} \in \texttt{T}^{m_{(1)}}$};
  \end{pgfscope}
  \begin{scope}[-latex]
          \draw (1) -- (2) node[midway,left] {\tt \footnotesize .value()};
          \draw (1) -- (3) node[midway,right] {\tt \footnotesize .adjoint()};
  \end{scope}
\end{tikzpicture}
\vspace{2mm}  \\
	(a) & & (b) 
\end{tabular} 
	\caption{Vector tangent (a) and adjoint (b) DAGs and layout of data types} \label{fig:dags}
\end{figure}

\Figure~\ref{fig:dags}~(a) shows a graphical illustration of the vector 
tangent model as a directed acyclic graph (DAG). Vertices represent the 
program variables \lstinline{x} and \lstinline{y} (implementing $\X$ and $\Y$, respectively) connected by an edge marking the differentiable 
data flow dependence with Jacobian $F'.$ All differentiable programs are 
assumed to be {\em context-sensitive} in the sense that their inputs
depend differentiably on an {\em upstream context} 
$\dot{{\bf c}} \in \R^{n^{(1)}}$ and a 
{\em downstream context} $\bar{{\bf c}} \in \R^{m_{(1)}}$ depends on its outputs; see \Figure~\ref{fig:dags}~(b) and further details on it in \Section~\ref{ssec:a}. The matrix
$X^{(1)}$ can hence be interpreted as the Jacobian of $\X$ wrt. $\dot{{\bf c}}.$
The chain rule yields the second part of \Equation~(\ref{eqn:tv}).

\subsubsection{Adjoints} \label{ssec:a}
Similar to tangent AD, adjoints come in both scalar and vector modes.
The {\em scalar adjoint program}
$$
f_{(1)} : \R^n  \times \R^{1 \times m} \rightarrow \R^m \times \R^{1 \times n} : \quad \begin{pmatrix}
\Y \\ X_{(1)} \end{pmatrix} = f_{(1)}(\X,Y_{(1)})
$$
augments the computation of the result $\Y$ of the differentiable program $F$ 
at the input $\X$ with the computation of the scalar adjoint 
$X_{(1)}$ as
\begin{equation} \label{eqn:as}
\begin{split}
\Y_j&=F(\X_i) \\
X_{(1)0,i_1}&=  F'_{j,i_1} \cdot Y_{(1)0,j} \; .
\end{split} 
\end{equation}
Note that adjoints of (column) vectors are row vectors, for example,
$\X \in \R^n \Rightarrow X_{(1)} \in \R^{1 \times n}$ and 
$\Y \in \R^m \Rightarrow Y_{(1)} \in \R^{1 \times m}.$ 
A single row corresponds to scalar adjoint mode.
Consequently, index notation yields a leading zero. 

Alternative formulations of the second part of \Equation~(\ref{eqn:as}) are
$$
\X_{(1)}^T=  \Y_{(1)}^T \cdot F'
$$
and
$$
\X_{(1)}=  (F')^T \cdot \Y_{(1)} \; .
$$
Adjoint subprograms may feature additional effects due to context-sensitivity.
Their inputs $\X$ can be inputs to further differentiable subprograms called 
after $F.$ Hence, their adjoints would have to be accumulated as sums of 
contributions
from any of the call sites. The nonincremental formulation of the adjoint in
\Equation~(\ref{eqn:as}) 
assumes initially vanishing
$X_{(1)}.$
Its extension to 
incremental adjoints is straightforward. 

Given $f_{(1)},$ a dense Jacobian can be accumulated by letting 
$Y_{(1)}$
range over the standard unit (row) vectors in $\R^{1 \times m}.$ 
If implemented correctly,\footnote{Note that $f_{(1)}$ could be implemented
by {\em preaccumulation} of $F'$ in tangent mode, followed by the evaluation
of $Y_{(1)} \cdot F'.$ ``Correct'' implementation refers to the Jacobian-free
approach due to the exploitation of associativity of the chain rule as 
described in more detail in \cite{Griewank2008EDP,Naumann2012TAo}.} 
then $\ERT(f_{(1)}) = \Omega \cdot \ERT(F)$
for some constant $\Omega>0.$ The actual value of $\Omega$ depends heavily on
the skills of the developer and/or the capabilities of the AD tool.
Typically, $\Omega \geq 2,$ with values of ten or more being common in 
some real-world scenarios.
Ultimately, the wall-clock time of Jacobian accumulation in adjoint mode 
can be estimated as $\ERT(F')={\mathcal O}(m \cdot \ERT(F)).$
Potential sparsity of $F'$ can and
should be exploited \cite{Gebremedhin2005WCI}.
Further improvements in runtime performance can be expected from the
exploitation of obvious parallelism.

Scalar adjoint AD applies \Equation~(\ref{eqn:as}) to all elemental operations
performed by the given differentiable program. 
Associativity of the chain rule of differentiation allows for the 
adjoint operations to be performed in the reverse order of 
the corresponding primal operations;
see \cite{Griewank2008EDP,Naumann2012TAo} for details. For example,
$v=\sin(x);$ $y=x \cdot v$ yields 
$x_{(1)} \inc v \cdot y_{(1)};$
$v_{(1)}=x \cdot y_{(1)};$
$x_{(1)} \inc \cos(x) \cdot v_{(1)}.$ 

The {\em vector adjoint program}
$$
F_{(1)} : \R^n \times \R^{m_{(1)} \times m} 
\rightarrow \R^m \times \R^{m_{(1)} \times n}: \begin{pmatrix}
\Y \\ X_{(1)} \end{pmatrix} = F_{(1)}(\X,Y_{(1)})
$$
augments the primal program $F$
with the computation of 
$X_{(1)} \in \R^{m_{(1)} \times n}$
as
\begin{equation} \label{eqn:av}
\begin{split}
\Y_j&=F(\X_i) \\
X_{(1)\mu_1,i_1}&= F'_{j,i_1} \cdot Y_{(1)\mu_1,j} \; .
\end{split}
\end{equation}
$m_{(1)}>0$ scalar adjoints are evaluated concurrently.
Given $F_{(1)},$ a dense Jacobian can be accumulated by setting $Y_{(1)}$
equal to the identity $I_m \in \R^{m \times m}.$
An initially vanishing $X_{(1)}$ is assumed in nonincremental vector adjoint 
mode.
The order of the wall-clock time of Jacobian accumulation remains unchanged.
Still, the performance of vector adjoint mode can be expected
to be superior to that of scalar adjoint mode, due to reuse of the derivatives
of the elemental functions in combination with vectorized arithmetic.

The following program computes the Jacobian of the Lighthouse example in
vector adjoint mode.
\begin{lstlisting}[label=lst:va]
#include "F.h"
#include "ad.h"

// abbreviation for adjoint type
template<typename T, int size=1>
using A_t=ad::adjoint_t<T,size>;

template<typename T>
void F_x(const X_t<T>& x_values, Y_X_t<T>& y_x) {
  // activate x and y
  X_t<A_t<T,m>> x; Y_t<A_t<T,m>> y;
  for (int i=0;i<n;++i) {
    // set x
    x(i).value()=x_values(i);
    // register x with  A_t<T,m>::tape
    x(i).register_input(); 
  }
  // run overloaded F
  F(x,y);
  // allocate vector of adjoints of A_t<T,m>::tape
  A_t<T,m>::tape::init_adjoints();
  // set Y_{(1)}
  for (int j=0;j<m;++j) 
    y(j).adjoint(j)=1;
  // interpret A_t<T,m>::tape
  A_t<T,m>::tape::interpret();
  // extract Jacobian from X_{(1)}
  for (int j=0;j<m;++j) 
    for (int i=0;i<n;++i) 
      y_x(j)(i)=x(i).adjoint(j);
  // convert tape to directed acyclic graph in dot format
  A_t<T,m>::tape::todot("dag.dot");
}	
\end{lstlisting}
The adjoint type \lstinline{ad::adjoint_t<T,size>} enables the explicit 
construction of the data dependence 
graph $G=(V,E)$ in \Figure~\ref{fig:lighthouse_dag} by overloading. A corresponding
data structure \lstinline{A_t<T, m>::tape} (the {\em tape}) is constructed in 
memory. Potential exhaustion of available memory calls
for advanced data flow reversal methods such as checkpointing \cite{Griewank1992ALG}.
The vertices represent values of generic type \lstinline{T}. 
Inputs (the elements of the vector \lstinline{x}) need to be registered explicitly
with the tape (line 16) in order to trigger its recording during the
execution of \lstinline{F} in line 19. 
Edges are labeled with elemental partial derivatives. An array of $|V|$ vectors, each containing $m_{(1)}$ elements
of type \lstinline{T}, is allocated in line 21 and used 
to backpropagate the given 
adjoints of the results in line 26, yielding corresponding adjoints of all intermediate 
and input values. This interpretation of $G$ implements the propagation of adjoints
described by the second part of \Equation ~(\ref{eqn:av}). 
The Jacobian is extracted from the adjoint components of \lstinline{x} in lines 28--30.
Again, correctness follows immediately from (the associativity of)
the chain rule of differentiation. A visualization of $G$ as in \Figure~\ref{fig:lighthouse_dag} can be generated by the \lstinline{todot} function called in
line 32. The \lstinline{dot} program provided by the Graphviz
 visualization software\footnote{\tt graphviz.org} is used to 
transform its output into PDF format.

\Figure~\ref{fig:dags}~(b) shows a graphical illustration of the vector 
adjoint model as a DAG. 
Analogous to \Figure~\ref{fig:dags}~(a), the matrix
$Y_{(1)}$ can be interpreted as the Jacobian of $\bar{{\bf c}}$ wrt. $\Y.$
The chain rule yields the second part of \Equation~(\ref{eqn:av}).

\section{Second Derivative Models} \label{sec:2}

Second derivatives are first derivatives of first derivatives. With tangent 
and adjoint modes at our disposal for first-order differentiation, four 
combinations yield second-order derivative programs. Both tangent and adjoint modes 
can be applied to tangents or adjoints, respectively.

\subsection{Chain Rule Revisited} \label{ssec:cr2}

Differentiable programs induce DAGs. 
Vertices represent tensors and edges $(V_\sigma,V_\tau)$ 
are labeled with the derivative of the tensor $V_\tau$ represented by its target
wrt. the tensor $V_\sigma$ represented by its source. For example, 
$$
F' \equiv \frac{d\; \Y}{d\; \X} \; , \quad X^{(1)} \equiv 
\frac{d\; \X}{d\; \dot{\bf c}} \; , \quad Y_{(1)} \equiv 
\frac{d\; \bar{\bf c}}{d\; \Y}
$$
in \Figure~\ref{fig:dags}. The chain rule of differentiation can be formulated
in terms of the DAG as
\begin{equation} \label{eqn:cr_dag}
\frac{d\; V_t}{d\; V_s}
= \sum_{\pi :\;V_s \rightarrow V_t} \prod_{(V_\sigma,V_\tau) \in \pi} 
\frac{\partial \; V_\tau}{\partial \; V_\sigma} \; .
\end{equation}
The total derivative of $V_t$ wrt. $V_s$ is accumulated as
the sum of the results of tensor chain products along all paths $\pi$ 
connecting $V_s$ and $V_t$ \cite{Baur1983TCo}. 
Products along paths denote ordered compositions of derivative maps, or 
equivalently, contractions over the corresponding intermediate tensor 
dimensions.
Both \Equation~(\ref{eqn:tv}) and 
\Equation~(\ref{eqn:av}) follow immediately from \Figure~\ref{fig:dags}. 
You may wish to verify that \Equation~(\ref{eqn:cr_dag}) yields the Jacobian
of the Lighthouse example reported in \Section~\ref{ssec:t} based on the DAG
in \Figure~\ref{fig:lighthouse_dag}.
Generalizations to higher derivative models follow immediately from the chain rule. 
DAGs provide a useful tool for understanding the challenging, 
yet essential, notation.

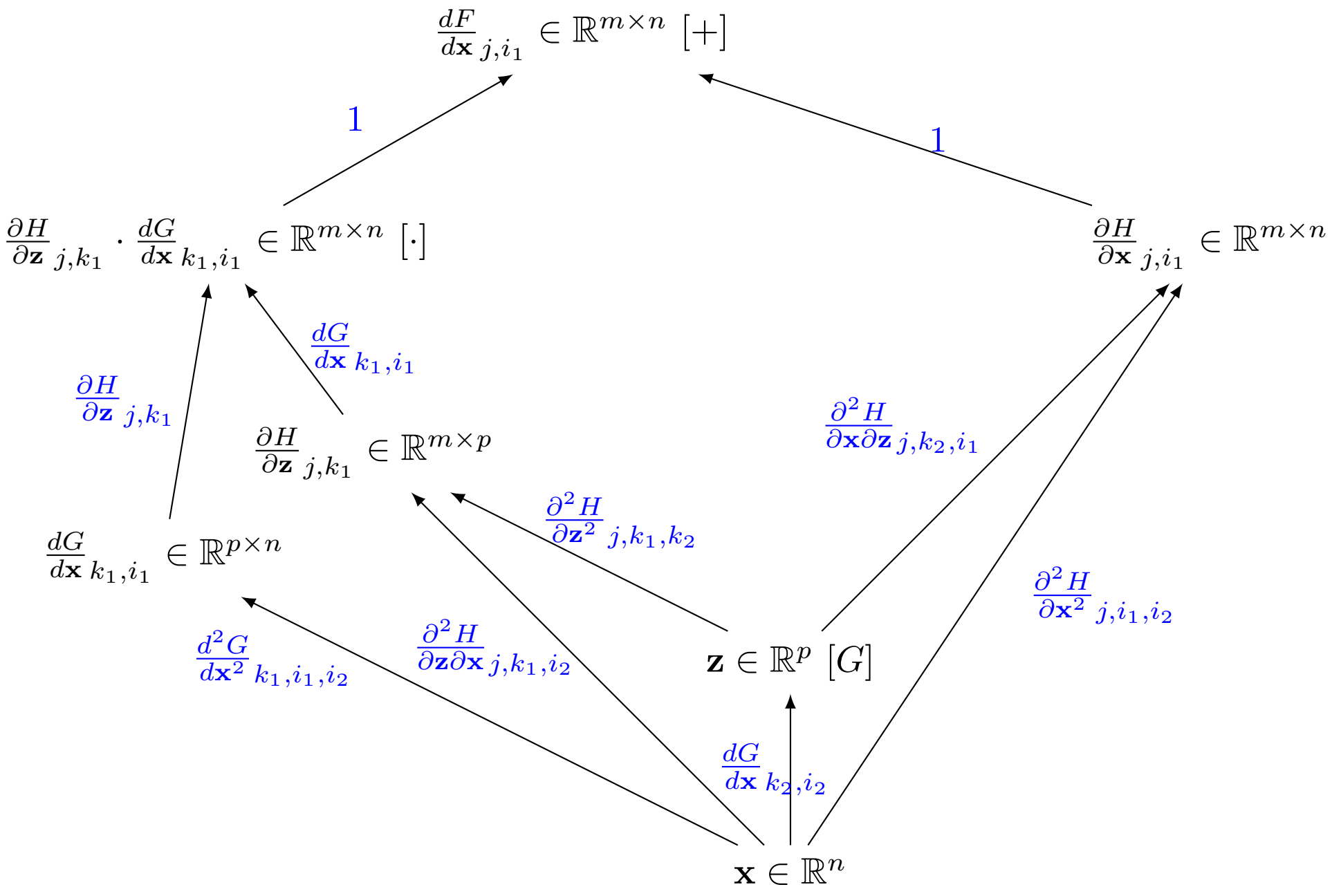
\begin{figure}
\centering
\begin{tikzpicture}[scale=1,transform shape]
\begin{pgfscope}
\node (x) at (8,0) {$\X \in \R^{n}$};
\node (G) at (8,2) {$\Z \in \R^{p}~[G]$};
\node (Gx) at (2,3) {$\frac{d G}{d \X}_{k_1,i_1} \in \R^{p \times n}$};
\node (Hx) at (12,6) {$\frac{\partial H}{\partial \X}_{j,i_1} \in \R^{m \times n}$};
\node (Hz) at (4,4) {$\frac{\partial H}{\partial \Z}_{j,k_1} \in \R^{m \times p}$};
        \node (*) at (2.5,6) {$\frac{\partial H}{\partial \Z}_{j,k_1} \cdot \frac{d G}{d \X}_{k_1,i_1} \in \R^{m \times n}~[\cdot]$};
        \node (+) at (6,8) {$\frac{d F}{d \X}_{j,i_1} \in \R^{m \times n}~[+]$};
\end{pgfscope}
\begin{scope}[-latex]
\draw (x) -- (G) node[midway,left,xshift=+5mm,yshift=-0mm] {\color{blue} $\frac{d G}{d \X}_{k_2,i_2}$};
\draw (x) -- (Gx) node[near end,left,xshift=+0mm] {\color{blue} $\frac{d^2 G}{d \X^2}_{k_1,i_1,i_2}$};
\draw (x) -- (Hx) node[midway,right,xshift=+2mm,yshift=-3mm] {\color{blue} $\frac{\partial^2 H}{\partial \X^2}_{j,i_1,i_2}$};
\draw (x) -- (Hz) node[midway,left,xshift=+0mm,yshift=+2mm] {\color{blue} $\frac{\partial^2 H}{\partial \Z \partial \X}_{j,k_1,i_2}$};
\draw (G) -- (Hx) node[midway,left,xshift=0mm,yshift=+3mm] {\color{blue} $\frac{\partial^2 H}{\partial \X \partial \Z}_{j,k_2,i_1}$};
\draw (G) -- (Hz) node[midway,above,xshift=+3mm] {\color{blue} $\frac{\partial^2 H}{\partial \Z^2}_{j,k_1,k_2}$};
\draw (Hz) -- (*) node[midway,right,xshift=-0mm] {\color{blue} $\frac{d G}{d \X}_{k_1,i_1}$};
\draw (Gx) -- (*) node[midway,left,xshift=0mm] {\color{blue} $\frac{\partial H}{\partial \Z}_{j,k_1}$};
\draw (*) -- (+) node[midway,left,xshift=-2mm,yshift=+2mm] {\color{blue} $1$};
\draw (Hx) -- (+) node[midway,right,xshift=+2mm] {\color{blue} $1$};
\end{scope}
\end{tikzpicture}

\caption{Second-Order Chain Rule} \label{fig:cr2}
\end{figure}
Assuming sufficiently smooth $G$ and $H,$ the
recursive application of the chain rule proceeds as expected. The second-order
chain rule 
    \begin{equation}
    \begin{split}
  F''_{j,i_1,i_2}&=\frac{d^2 F}{d \X^2}_{j,i_1,i_2}=\left ( \frac{\partial^2 H}{\partial \Z^2}_{j,k_1,k_2}
\cdot \frac{d G}{d \X}_{k_2,i_2} + \frac{\partial^2 H}{\partial \Z \partial \X}_{j,k_1,i_2} \right ) \cdot \frac{d G}{d \X}_{k_1,i_1}
\\&\quad +\frac{\partial H}{\partial \Z}_{j,k_1} \cdot \frac{d^2 G}{d \X^2}_{k_1,i_1,i_2} + \frac{\partial^2 H}{\partial \X^2}_{j,i_1,i_2} + \frac{\partial^2 H}{\partial \X \partial \Z}_{j,k_2,i_1} \cdot \frac{d G}{d \X}_{k_2,i_2} \; .
        \end{split}
\label{eqn:cr2}
        \end{equation}
follows immediately from \Figure~\ref{fig:cr2}. 
Note that for $$A_{j_1,k_1}=(a_{j_1,k_1})=\frac{\partial H}{\partial \Z}_{j_1,k_1} \quad \text{and} \quad 
B_{k_1,i_1}=(b_{k_1,i_1})=\frac{d G}{d \X}_{k_1,i_1}$$ yielding $C_{j_1,i_1}=(c_{j_1,i_1})=A_{j_1,k_1} \cdot B_{k_1,i_1},$
	$$
	\frac{\partial C_{j_1,i_1}}{\partial A_{j_1,k_1}} = B_{k_1,i_1} 
	\quad \text{and} \quad 
	\frac{\partial C_{j_1,i_1}}{\partial B_{k_1,i_1}} = A_{j_1,k_1} 
	$$
	follow from
	$$
	\frac{\partial c_{j_1,i_1}}{\partial a_{j_1,k_1}} = b_{k_1,i_1} 
	\quad \text{and} \quad 
	\frac{\partial c_{j_1,i_1}}{\partial b_{k_1,i_1}} = a_{j_1,k_1} 
	$$
	due to
	$$c_{j_1,i_1}= \sum_{k_1=0}^{p-1} a_{j_1,k_1} \cdot b_{k_1,i_1} \;\; \text{for}~i_1=0,\ldots,n-1~\text{and}~j_1=0,\ldots,m-1.$$ 
Identity factors represented by Kronecker deltas are typically used to 
place the nonzero entries inside the four-dimensional tensors that represent both partial
derivatives of $C.$ This notational overhead can be 
omitted from the tensor 
notation whenever their effect is captured by the identification of the 
corresponding index labels.
The resulting expressions represent the action of the derivative tensors in 
indexed contractions rather than their explicit storage as multidimensional 
arrays.
Higher-order chain rules can be derived accordingly. 

Tensor dimensions are identified by their index labels rather than by their 
positions in an ordered list. Permutations of index labels, together with 
their associated tensor dimensions, are considered equivalent. 
Factors in indexed contractions can hence be reordered, for example,
\begin{align*}
	F''_{j,i_1,i_2}&=
		\frac{d G}{d \X}_{k_1,i_1} \cdot 
		\frac{\partial^2 H}{\partial \Z^2}_{j,k_1,k_2}
		\cdot \frac{d G}{d \X}_{k_2,i_2} + \ldots \\
		&=
		\frac{\partial^2 H}{\partial \Z^2}_{j,k_1,k_2}
		\cdot \frac{d G}{d \X}_{k_2,i_2} 
		\cdot \frac{d G}{d \X}_{k_1,i_1} + \ldots \\
		&= \ldots
\end{align*}
in \Figure~\ref{fig:cr2}.
For improved 
readability, we order indices canonically according to
$$
(\mu_\alpha),~
(j_\beta),~
(k_\gamma),~
(i_\delta),~
(\nu_\epsilon) 
$$
for $\alpha, \beta, \gamma, \delta, \epsilon=1,\ldots$ in the following.

\subsection{Tangents of Tangents} 

Instantiation of the tangent type provided by the \lstinline{ad.h} library with the 
same tangent 
type instantiated with a built-in floating-point type (for example, \lstinline{float}) yields scalar tangent of 
scalar tangent (STST; for example, using the abbreviated type definition from
\Section~\ref{ssec:t}, \lstinline{T_t<T_t<float>>}) and vector tangent of vector tangent (VTVT) programs.
The mixed variants (STVT and VTST) are also supported. We prove the
correctness of
the VTVT scenario, thereby also establishing the correctness of STST, STVT, and VTST.
Moreover, the {\em usefulness} \cite{Hascoet2005TBR} of all computed values is 
shown through the identification of data flow dependences of second 
derivatives of compositions of differentiable programs.
\begin{figure}
\begin{center}
\begin{tikzpicture}[scale=1,transform shape]
\begin{pgfscope}
\node (dc) at (3.5,-2.5) {$\dot{\bf c}_{\nu_2} \in \R^{n^{(2)}}$};
\node (x) at (0,0) {$\X_{i_2} \in \R^n$};
\node (y) at (0,5) {$\Y_j \in \R^m~[F]$};
\node (dF) at (3.5,2.5) {$F'_{j,i_1} \in \R^{m \times n}$};
\node (X_t) at (7,0) {$X_{i_1,\nu_1}^{(1)} \in \R^{n \times n^{(1)}}$};
\node (Y_t) at (7,5) {$Y_{j,\nu_1}^{(1)} \in \R^{m \times n^{(1)}}~[\cdot]$};
\end{pgfscope}
\begin{scope}[-latex]
\draw (dc) -- (x) node[midway,left,xshift=-2mm] {\color{purple}$X^{(2)}_{i_2,\nu_2} \in \R^{n \times n^{(2)}}$};
\draw (dc) -- (X_t) node[midway,right,xshift=+2mm]
{\color{purple}$X^{(1,2)}_{i_1,\nu_1,\nu_2} \in \R^{n \times n^{(1)} \times n^{(2)}}$};
	\draw (x) -- (y) node[midway,left] {\color{blue}$F'_{j,i_2} \in \R^{m \times n}$};
	\draw (x) -- (dF) node[midway,right,xshift=+2mm] {\color{blue}$F''_{j,i_1,i_2} \in \R^{m \times n \times n}$};
\draw (dF) -- (Y_t) node[midway,left] {\color{blue}$X_{i_1,\nu_1}^{(1)} \in \R^{n \times n^{(1)}}$};
	\draw (X_t) -- (Y_t) node[midway,right] {\color{blue}$F'_{j,i_1} \in \R^{m \times n}$};
\end{scope}
\end{tikzpicture} 
\vspace{5mm} \\
\begin{tikzpicture}
  \begin{pgfscope}
          \node (1) at (3,4) {$\texttt{T\_t<T\_t<}\texttt{T},n^{(2)}\texttt{>},n^{(1)}\texttt{>}$};
    \node (2) at (1.5,2) {$\texttt{T\_t<}\texttt{T},n^{(2)}\texttt{>}$};
          \node (3) at (4.5,2) {$\texttt{T\_t<}\texttt{T},n^{(2)}\texttt{>}$};
          \node (4) at (-1.5,0) {$\V \in \texttt{T}$};
          \node (5) at (1.5,0) {$V^{(2)} \in \texttt{T}^{n^{(2)}}$};
          \node (6) at (4.5,0) {$V^{(1)} \in \texttt{T}^{n^{(1)}}$};
          \node (7) at (7.5,0) {$V^{(1,2)} \in \texttt{T}^{n^{(1)} \times n^{(2)} }$};
  \end{pgfscope}
  \begin{scope}[-latex]
          \draw (1) -- (2) node[midway,left] {\tt \footnotesize .value()};
          \draw (1) -- (3) node[midway,right] {\tt \footnotesize .tangent()};
          \draw (2) -- (4) node[near end,left] {\tt \footnotesize .value()};
          \draw (2) -- (5) node[near end,left] {\tt \footnotesize .tangent()};
          \draw (3) -- (6) node[near end,right] {\tt \footnotesize .value()};
          \draw (3) -- (7) node[near end,right] {\tt \footnotesize .tangent()};
  \end{scope}
\end{tikzpicture} 
\end{center}

\caption{Vector tangent DAG of first-order vector tangent of $\Y=F(\X)$ and layout of vector tangent of vector tangent data type.} \label{fig:tvtv}
\end{figure}
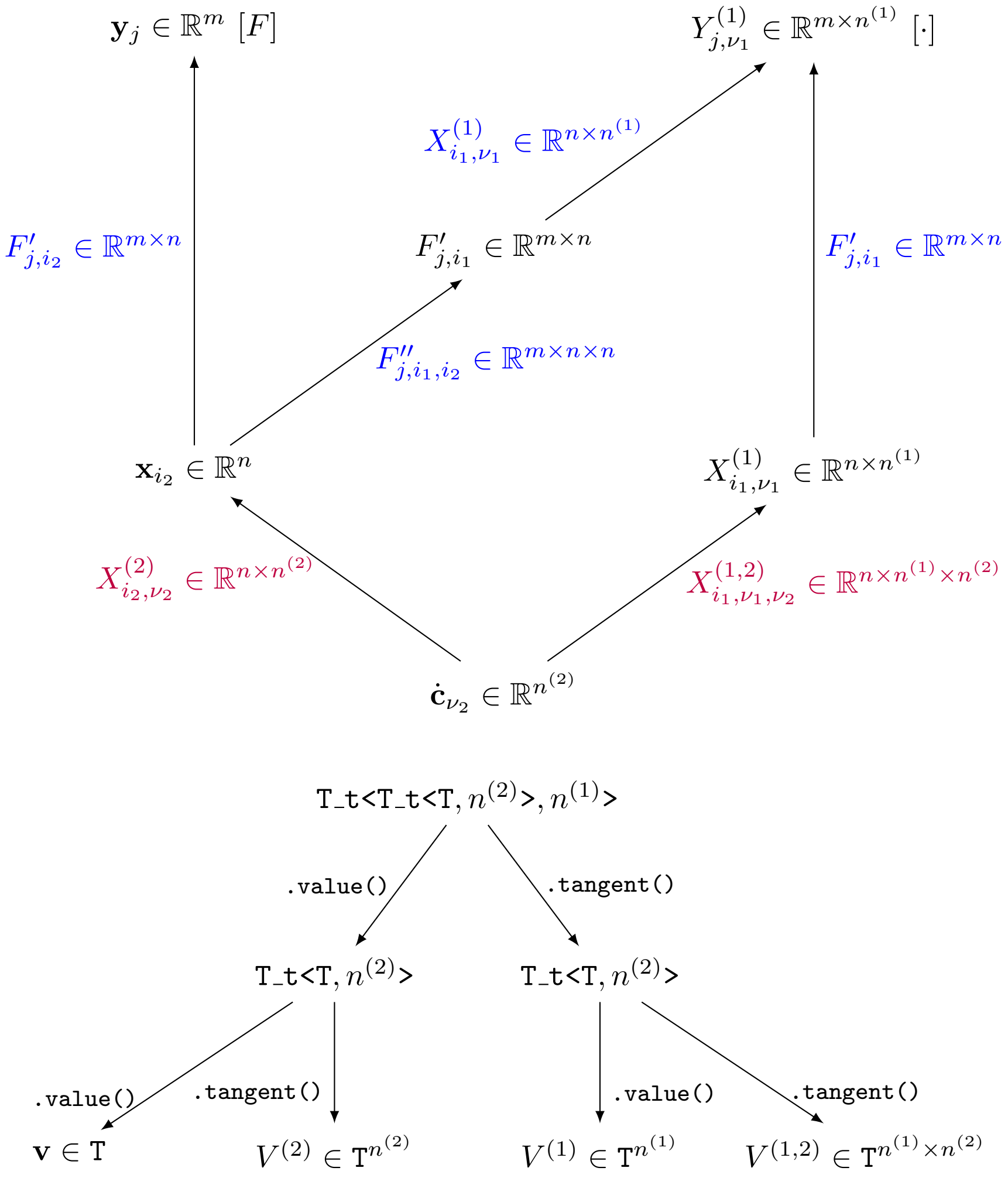

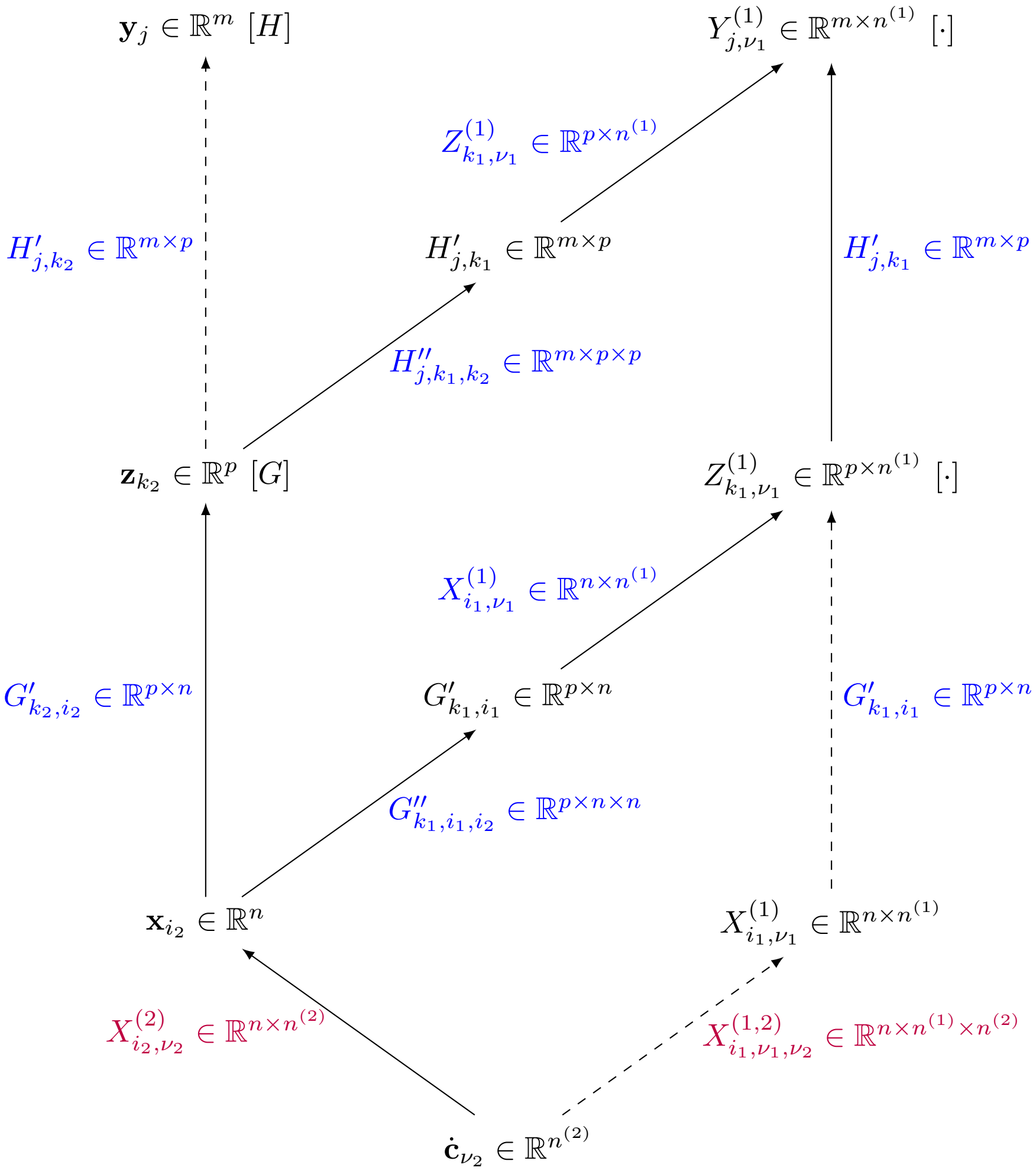
\begin{figure}
\begin{center}
\begin{tikzpicture}[scale=1,transform shape]
\begin{pgfscope}
\node (dc) at (3.5,-2.5) {$\dot{\bf c}_{\nu_2} \in \R^{n^{(2)}}$};
\node (x) at (0,0) {$\X_{i_2} \in \R^n$};
\node (z) at (0,5) {$\Z_{k_2} \in \R^p~[G]$};
\node (y) at (0,10) {$\Y_j \in \R^m~[H]$};
\node (dG) at (3.5,2.5) {$G'_{k_1,i_1} \in \R^{p \times n}$};
\node (dH) at (3.5,7.5) {$H'_{j,k_1} \in \R^{m \times p}$};
\node (X_t) at (7,0) {$X_{i_1,\nu_1}^{(1)} \in \R^{n \times n^{(1)}}$};
\node (Z_t) at (7,5) {$Z_{k_1,\nu_1}^{(1)} \in \R^{p \times n^{(1)}}~[\cdot]$};
\node (Y_t) at (7,10) {$Y_{j,\nu_1}^{(1)} \in \R^{m \times n^{(1)}}~[\cdot]$};
\end{pgfscope}
\begin{scope}[-latex]
\draw (dc) -- (x) node[midway,left,xshift=-2mm] {\color{purple}$X^{(2)}_{i_2,\nu_2} \in \R^{n \times n^{(2)}}$};
\draw[dashed] (dc) -- (X_t) node[midway,right,xshift=+2mm]
{\color{purple}$X^{(1,2)}_{i_1,\nu_1,\nu_2} \in \R^{n \times n^{(1)} \times n^{(2)}}$};
	\draw (x) -- (z) node[midway,left] {\color{blue}$G'_{k_2,i_2} \in \R^{p \times n}$};
	\draw (x) -- (dG) node[midway,right,xshift=+2mm] {\color{blue}$G''_{k_1,i_1,i_2} \in \R^{p \times n \times n}$};
\draw (dG) -- (Z_t) node[midway,left] {\color{blue}$X_{i_1,\nu_1}^{(1)} \in \R^{n \times n^{(1)}}$};
	\draw[dashed] (X_t) -- (Z_t) node[midway,right] {\color{blue}$G'_{k_1,i_1} \in \R^{p \times n}$};
	\draw[dashed] (z) -- (y) node[midway,left] {\color{blue}$H'_{j,k_2} \in \R^{m \times p}$};
	\draw (z) -- (dH) node[midway,right,xshift=+2mm] {\color{blue}$H''_{j,k_1,k_2} \in \R^{m \times p \times p}$};
\draw (dH) -- (Y_t) node[midway,left] {\color{blue}$Z_{k_1,\nu_1}^{(1)} \in \R^{p \times n^{(1)}}$};
	\draw (Z_t) -- (Y_t) node[midway,right] {\color{blue}$H'_{j,k_1} \in \R^{m \times p}$};
\end{scope}
\end{tikzpicture}
\end{center}
\caption{Vector tangent DAG of first-order vector tangent of $\Y=H(G(\X)).$} \label{fig:tvtv_ext}
\end{figure}

\begin{lemma} \label{lem:vtvt}
The application of vector tangent AD to a vector tangent program $$
\begin{pmatrix}
\Y \\
Y^{(1)} 
\end{pmatrix}
=
F^{(1)} \left (\X,X^{(1)}\right )$$ 
yields the {\em vector tangent of vector tangent program}
\begin{align*}
F^{(1,2)} &: \R^n \times \R^{n \times n^{(2)}} \times \R^{n \times n^{(1)}} 
\times \R^{n \times n^{(1)} \times n^{(2)}} \\
&\quad \rightarrow \R^m \times \R^{m \times n^{(2)}} \times \R^{m \times n^{(1)}} 
\times \R^{m \times n^{(1)} \times n^{(2)}} : \\
\begin{pmatrix}
\Y \\
Y^{(2)} \\
Y^{(1)} \\
Y^{(1,2)} 
\end{pmatrix}
&=
F^{(1,2)}(\X,X^{(2)},X^{(1)},X^{(1,2)})
\end{align*}
defined by 
\begin{equation} \label{eqn:tvtv}
\begin{split}
\Y&=F(\X) \\
Y^{(2)}_{j,\nu_2}&= F'_{j,i_2} \cdot X^{(2)}_{i_2,\nu_2} \\
Y^{(1)}_{j,\nu_1}&= F'_{j,i_1} \cdot X^{(1)}_{i_1,\nu_1} \\
Y^{(1,2)}_{j,\nu_1,\nu_2}&=  F''_{j,i_1,i_2} \cdot X^{(1)}_{i_1,\nu_1} \cdot X^{(2)}_{i_2,\nu_2}+F'_{j,i_1} \cdot X^{(1,2)}_{i_1,\nu_1,\nu_2} \; .
\end{split}
\end{equation} 
\end{lemma}
\begin{proof} 
Correctness
follows from the chain rule of differentiation as illustrated in \Figure~\ref{fig:tvtv}.
The tangent program is embedded in an upstream context with input $\dot{\bf c}$ 
such that $\X=\X(\dot{\bf c})$ and $X^{(1)}=X^{(1)}(\dot{\bf c})$ are assumed to
be differentiable with Jacobians $X^{(2)}$ and $X^{(1,2)},$ respectively.
Multiplication of elemental Jacobians (represented by the edge labels) along 
paths followed by adding the results of
parallel paths as in \Equation~(\ref{eqn:cr_dag}) yields \Equation~(\ref{eqn:tvtv}).

Consider the differentiable program $\Y=F(\X)=H(G(\X))$ composed of
differentiable subprograms $\Y=H(\Z)$ and $\Z=G(\X).$
Usefulness 
of $Z^{(1)},$ $Z^{(2)}$ and $Z^{(1,2)}$ follows from
\begin{align*}
        &F''_{j,i_1,i_2} \cdot X^{(1)}_{i_1,\nu_1} \cdot X^{(2)}_{i_2,\nu_2} \\
                &\quad = H''_{j,k_1,k_2}\cdot G'_{k_1,i_1} \cdot G'_{k_2,i_2}\cdot X^{(1)}_{i_1,\nu_1} \cdot X^{(2)}_{i_2,\nu_2} +H'_{j,k_1} \cdot G''_{k_1,i_1,i_2} \cdot X^{(1)}_{i_1,\nu_1} \cdot X^{(2)}_{i_2,\nu_2} \\ &\quad =
                H''_{j,k_1,k_2}\cdot \underset{={Z}_{k_1,\nu_1}^{(1)}}{\underbrace{G'_{k_1,i_1}
                \cdot {X}_{i_1,\nu_1}^{(1)}
                }}
                \cdot \underset{={Z}_{k_2,\nu_2}^{(2)}}{\underbrace{G'_{k_2,i_2}
                \cdot {X}_{i_2,\nu_2}^{(2)}}}
                +H'_{j,k_1} \cdot \underset{={Z}_{k_1,\nu_1,\nu_2}^{(1,2)}~\text{at}~{X}^{(1,2)}_{i_1,\nu_1,\nu_2}=0}{\underbrace{G''_{k_1,i_1,i_2} \cdot {X}_{i_1,\nu_1}^{(1)} \cdot {X}_{i_2,\nu_2}^{(2)}
                }} \; ,
        \end{align*}
implying usefulness of 
$Y^{(1)},$ $Y^{(2)}$ and $Y^{(1,2)}$ in \Equation~(\ref{eqn:tvtv}) under the 
assumption that $F$ is embedded in a downstream context as in 
\Figure~\ref{fig:dags}~(b). 
A corresponding extension of \Figure~\ref{fig:tvtv} for $\Y=H(G(\X))$ is 
shown in \Figure~\ref{fig:tvtv_ext}. It
yields the necessary data dependences as a consequence of paths connecting $\dot{\bf c}$ with $Y^{(1)}.$ The solid edges contribute to the previously 
investigated second-order term.
\end{proof}
A dense Hessian is computed by setting
$X^{(1)}=X^{(2)}=I_n$ and
$X^{(1,2)}=0.$ The corresponding Jacobian appears in
both $Y^{(1)}$ and $Y^{(2)}.$
The wall-clock time scales
as ${\mathcal O}(n^2 \cdot \ERT(F)).$ 
Corresponding equations for the STST, STVT, and VTST scenarios follow
immediately as special cases of \Equation~(\ref{eqn:tvtv}). Scalar tangents 
imply the need for ranging over the corresponding standard unit vectors for
accumulation of a dense Hessian.

The Hessian $F''=(f''_{j,i_1,i_2})$ is symmetric wrt. its input dimensions if $F$ is twice continuously 
differentiable, that is, $f''_{j,i_1,i_2}=f''_{j,i_2,i_1}$ for $j=0,\ldots,m-1$ and $i_1,i_2=0,\ldots,n-1.$
Straightforward exploitation of potential symmetry is possible in STST mode, 
where
$\X^{(1)}$ and $\X^{(2)}$ need to range over the
standard unit vectors in $\R^n$ such that only entries in
the lower (or upper) triangular submatrix of the Hessian are computed. 
Refer to \Listing~\ref{lst:stst} in Appendix~\ref{app:2} for an implementation with \lstinline{ad.h}.

\subsection{Tangent of Adjoint} 

Instantiation of the adjoint type from \lstinline{ad.h} with the tangent 
type instantiated with a built-in floating-point type yields scalar tangent of 
scalar adjoint (STSA; for example, using the abbreviated type definitions from
\Section~\ref{ssec:t} and \ref{ssec:a}, \lstinline{A_t<T_t<float>>}) programs 
as well as the corresponding VTVA, VTSA and STVA variants. We prove 
correctness of
VTVA, thereby also establishing the correctness of the other three scenarios.
Again, the usefulness of all computed values is shown.

\begin{figure}
\begin{center}
\begin{tikzpicture}[scale=1,transform shape]
\begin{pgfscope}
          \node (s) at (3.5,-2.5) {$\dot{\bf c}_{\nu_2} \in \R^{n^{(2)}}$};
          \node (x) at (0,0) {$\X_{i_2} \in \R^n$};
          \node (dF) at (3.5,2.5) {$F'_{j,i_1} \in \R^{m \times n}$};
          \node (dFy1i) at (7,5) {${X_{(1)}}_{\mu_1,i_1} \in \R^{m_{(1)} \times n} [\cdot]$};
    \node (y1i) at (7,0) {${Y_{(1)}}_{\mu_1,j} \in \R^{m_{(1)} \times m}$};
    \node (y) at (0,5) {$\Y_j \in \R^{m} [F]$};
  \end{pgfscope}
  \begin{scope}[-latex]
          \draw (s) -- (x)  node[midway,left,xshift=-1mm,yshift=-2mm] {\color{purple}$X^{(2)}_{i_2,\nu_2} \in \R^{n \times n^{(2)}}$};
          \draw (s) -- (y1i) node[midway,right,xshift=+1mm,yshift=-2mm] {\color{purple}${Y_{(1)}^{(2)}}_{\mu_1,j,\nu_2} \in \R^{m_{(1)} \times m \times n^{(2)}}$};
          \draw (x) -- (y) node[midway,left] {\color{blue}$F'_{j,i_2} \in \R^{m \times n}$};
          \draw (x) -- (dF) node[midway,right,xshift=+1mm,yshift=-2mm] {\color{blue}$F''_{j,i_1,i_2} \in \R^{m \times n \times n}$};
    \draw (dF) -- (dFy1i) node[midway,left] {\color{blue}${Y_{(1)}}_{\mu_1,j} \in \R^{m_{(1)} \times m}$};
          \draw (y1i) -- (dFy1i) node[midway,right] {\color{blue}$F'_{j,i_1} \in \R^{m \times n}$};
\end{scope}
\end{tikzpicture}
\vspace{5mm} \\
\begin{tikzpicture}
  \begin{pgfscope}
          \node (1) at (3,4) {$\texttt{A\_t<T\_t<}\texttt{T},n^{(2)}\texttt{>},m_{(1)}\texttt{>}$};
    \node (2) at (1.5,2) {$\texttt{T\_t<}\texttt{T},n^{(2)}\texttt{>}$};
          \node (3) at (4.5,2) {$\texttt{T\_t<}\texttt{T},n^{(2)}\texttt{>}$};
          \node (4) at (-1.5,0) {$\V \in \texttt{T}$};
          \node (5) at (1.5,0) {$V^{(2)} \in \texttt{T}^{n^{(2)}}$};
          \node (6) at (4.5,0) {$V_{(1)} \in \texttt{T}^{m_{(1)}}$};
	  \node (7) at (7.5,0) {$V_{(1)}^{(2)} \in \texttt{T}^{m_{(1)} \times n^{(2)} }$};
  \end{pgfscope}
  \begin{scope}[-latex]
          \draw (1) -- (2) node[midway,left] {\tt \footnotesize .value()};
          \draw (1) -- (3) node[midway,right] {\tt \footnotesize .adjoint()};
          \draw (2) -- (4) node[near end,left] {\tt \footnotesize .value()};
          \draw (2) -- (5) node[near end,left] {\tt \footnotesize .tangent()};
          \draw (3) -- (6) node[near end,right] {\tt \footnotesize .value()};
          \draw (3) -- (7) node[near end,right] {\tt \footnotesize .tangent()};
  \end{scope}
\end{tikzpicture} 
\end{center}
\caption{Vector tangent DAG of first-order vector adjoint of $\Y=F(\X)$ and layout of vector tangent of vector adjoint data type.} \label{fig:tvav}
\end{figure}
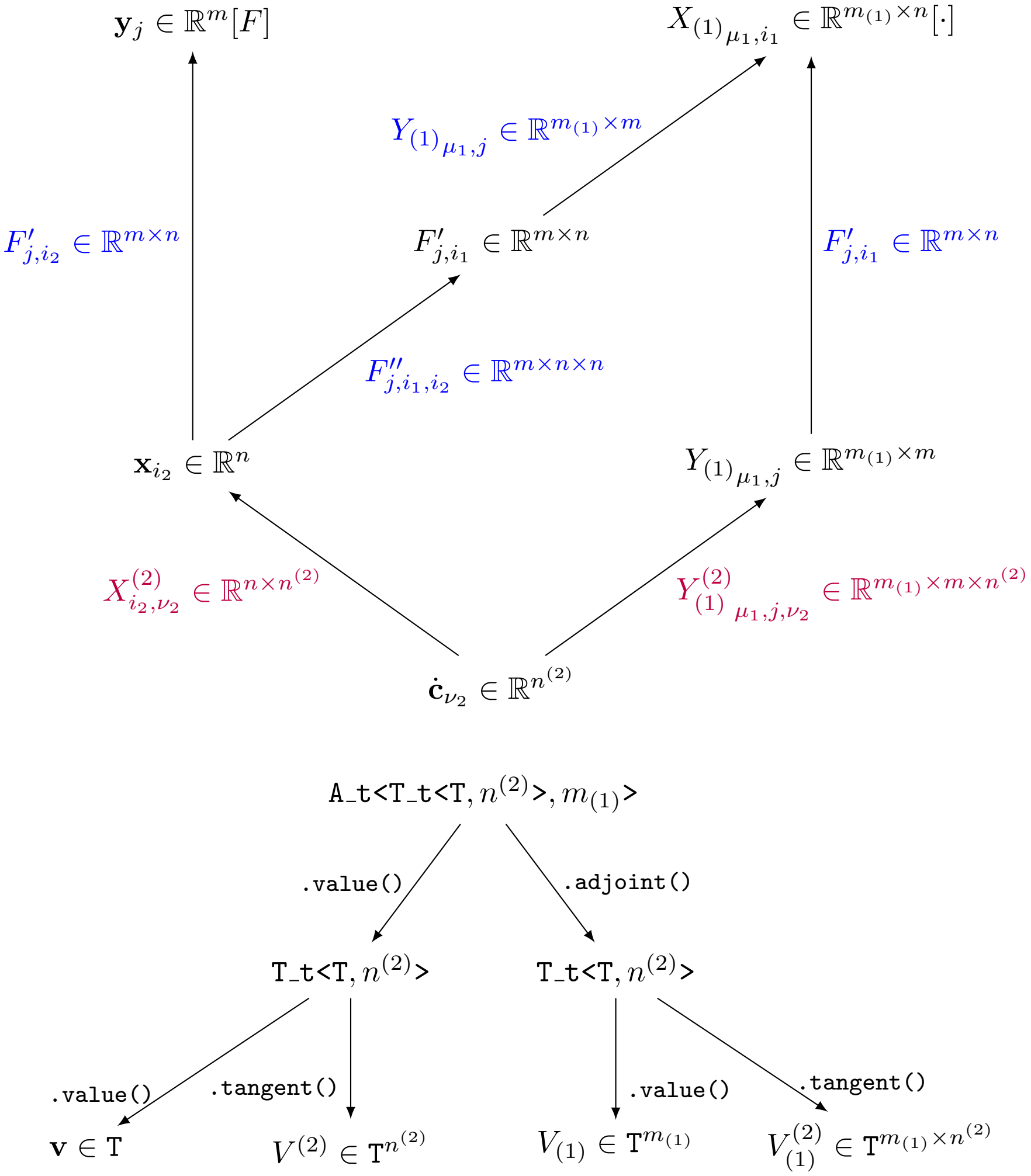

\begin{figure}
\begin{center}
\begin{tikzpicture}[scale=1,transform shape]
\begin{pgfscope}
          \node (s) at (3.5,-2.5) {$\dot{\bf c}_{\nu_2} \in \R^{n^{(2)}}$};
          \node (x) at (0,0) {$\X_{i_2} \in \R^n$};
    \node (z) at (0,5) {$\Z_{k_2} \in \R^{p} [G]$};
    \node (y) at (0,10) {$\Y_j \in \R^{m} [H]$};
          \node (dG) at (3.5,2.5) {$G'_{k_1,i_1} \in \R^{p \times n}$};
          \node (dH) at (3.5,9) {$H'_{j,k_1} \in \R^{m \times p}$};
          \node (Z) at (7,5) {${Z_{(1)}}_{\mu_1,k_1} \in \R^{m_{(1)} \times p} [\cdot]$};
          \node (X) at (7,10) {${X_{(1)}}_{\mu_1,i_1} \in \R^{m_{(1)} \times n} [\cdot]$};
    \node (Y) at (7,0) {${Y_{(1)}}_{\mu_1,j} \in \R^{m_{(1)} \times m}$};
  \end{pgfscope}
  \begin{scope}[-latex]
          \draw (s) -- (x)  node[midway,left,xshift=-1mm,yshift=-2mm] {\color{purple}$X^{(2)}_{i_2,\nu_2} \in \R^{n \times n^{(2)}}$};
          \draw[dashed] (s) -- (Y) node[midway,right,xshift=+1mm,yshift=-2mm] {\color{purple}${Y_{(1)}^{(2)}}_{\mu_1,j,\nu_2} \in \R^{m_{(1)} \times m \times n^{(2)}}$};
          \draw (x) -- (z) node[midway,left] {\color{blue}$G'_{k_2,i_2} \in \R^{p \times n}$};
          \draw[dashed] (z) -- (y) node[midway,left] {\color{blue}$H'_{j,k_2} \in \R^{m \times p}$};
          \draw (x) -- (dG) node[midway,right,xshift=0mm,yshift=-2mm] {\color{blue}$G''_{k_1,i_1,i_2} \in \R^{p \times n \times n}$};
          \draw (z) -- (dH) node[near start,right,xshift=+1mm,yshift=-2mm] {\color{blue}$H''_{j,k_1,k_2} \in \R^{m \times p \times p}$};
    \draw (dH) -- (Z) node[midway,left,xshift=-1mm] {\color{blue}${Y_{(1)}}_{\mu_1,j} \in \R^{m_{(1)} \times m}$};
    \draw (dG) -- (X) node[near start,left,xshift=-.5cm,yshift=-1cm] {\color{blue}${Z_{(1)}}_{\mu_1,k_1} \in \R^{m_{(1)} \times p}$};
          \draw (Z) -- (X) node[midway,right] {\color{blue}$G'_{k_1,i_1} \in \R^{p \times n}$};
          \draw[dashed] (Y) -- (Z) node[midway,right] {\color{blue}$H'_{j,k_1} \in \R^{m \times p}$};
\end{scope}
\end{tikzpicture}
\end{center}
\caption{Vector tangent DAG of first-order vector adjoint of $\Y=H(G(\X)).$} \label{fig:tvav_ext}
\end{figure}
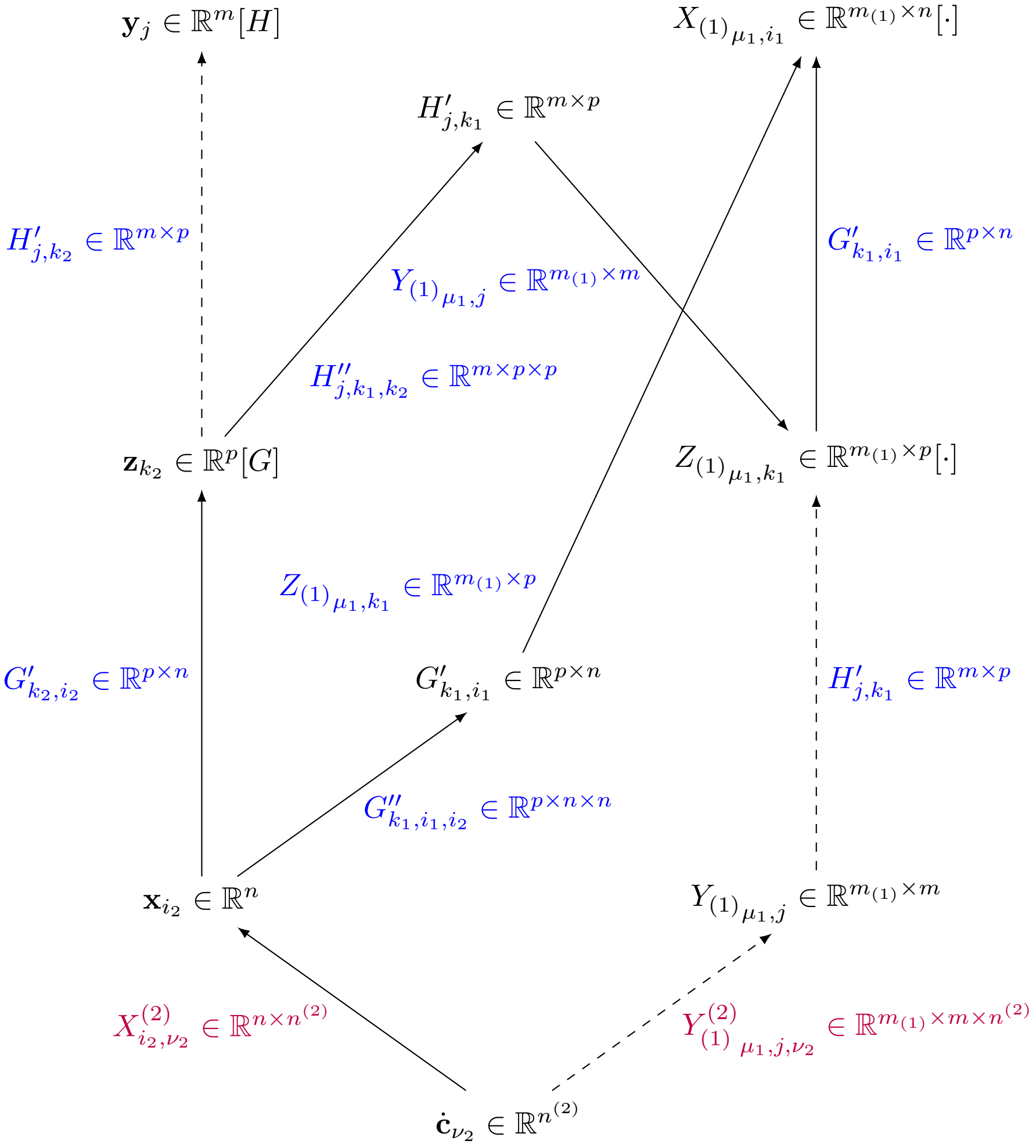
\begin{lemma} \label{lem:vtva}
The application of vector tangent AD to a vector adjoint program
$$
\begin{pmatrix}
\Y \\
X_{(1)}
\end{pmatrix}
=
F_{(1)}\left (\X,Y_{(1)} \right )
$$
yields the {\em vector tangent of vector adjoint program}
\begin{align*}
F_{(1)}^{(2)} &: \R^n \times \R^{n \times n^{(2)}} 
\times \R^{m_{(1)} \times m}
\times \R^{m_{(1)} \times m \times n^{(2)}} \\
&\quad \rightarrow \R^m \times \R^{m \times n^{(2)}} \times \R^{m_{(1)} \times n} 
\times \R^{m_{(1)} \times n \times n^{(2)}} : \\
\begin{pmatrix}
\Y \\
Y^{(2)} \\
X_{(1)} \\
X^{(2)}_{(1)} 
\end{pmatrix} &= F_{(1)}^{(2)}\left (\X,X^{(2)},Y_{(1)},Y_{(1)}^{(2)} \right )
\end{align*}
defined by
\begin{equation} \label{eqn:tvav}
\begin{split}
\Y&=F(\X) \\
Y^{(2)}_{j,\nu_2}&= F'_{j,i_2} \cdot X^{(2)}_{i_2,\nu_2} \\
X_{(1)\mu_1,i_1}&= F'_{j,i_1} \cdot Y_{(1)\mu_1,j} \\
X^{(2)}_{(1)\mu_1,i_1,\nu_2}&= F''_{j,i_1,i_2} \cdot Y_{(1)\mu_1,j} \cdot X^{(2)}_{i_2,\nu_2}+F'_{j,i_1} \cdot Y^{(2)}_{(1)\mu_1,j,\nu_2} \; .
\end{split}
\end{equation}
\end{lemma}
\begin{proof}
Correctness
follows from the chain rule of differentiation as illustrated in \Figure~\ref{fig:tvav}.
The adjoint program is embedded in an upstream context with input $\dot{\bf c}$ 
such that $\X=\X(\dot{\bf c})$ and $Y_{(1)}=Y_{(1)}(\dot{\bf c})$ are assumed to
be differentiable with Jacobians $X^{(2)}$ and $Y_{(1)}^{(2)},$ respectively.
Multiplication of elemental Jacobians (represented by the edge labels) along 
paths followed by adding the results of
parallel paths as in \Equation~(\ref{eqn:cr_dag}) yields \Equation~(\ref{eqn:tvav}).

Consider the differentiable program $\Y=F(\X)=H(G(\X))$ composed of
differentiable subprograms $\Y=H(\Z)$ and $\Z=G(\X).$
Usefulness of 
$Z^{(2)},$ $Z_{(1)}$, and $Z_{(1)}^{(2)}$ follows from
 \begin{align*}
                &F''_{j,i_1,i_2} \cdot {Y_{(1)}}_{\mu_1,j} \cdot X^{(2)}_{i_2,\nu_2} \\
                &\quad =H''_{j,k_1,k_2}\cdot G'_{k_1,i_1} \cdot G'_{k_2,i_2}\cdot {Y_{(1)}}_{\mu_1,j} \cdot X^{(2)}_{i_2,\nu_2} +H'_{j,k_1} \cdot G''_{k_1,i_1,i_2} \cdot {Y_{(1)}}_{\mu_1,j} \cdot X^{(2)}_{i_2,\nu_2} \\ &\quad = 
                \underset{={{Z}_{{(1)}_{\mu_1,k_1,\nu_2}}^{(2)}}~\text{at}~{Y}_{{(1)}_{\mu_1,j,\nu_2}}^{(2)}=0
                }{\underbrace{
                H''_{j,k_1,k_2}
                \cdot {Y}_{{{(1)}}_{\mu_1,j}} \cdot
                \underset{={{Z}_{k_2,\nu_2}^{(2)}}}{\underbrace{
                G'_{k_2,i_2}
                \cdot {X}_{i_2,\nu_2}^{(2)}}}}}
                \cdot G'_{k_1,i_1}
                +
                \underset{={{Z}_{{(1)}_{\mu_1,k_1}}}}{\underbrace{
                H'_{j,k_1} \cdot
                {Y}_{{(1)}_{\mu_1,j}}}} \cdot
                G''_{k_1,i_1,i_2}
                \cdot {X}_{i_2,\nu_2}^{(2)} \; ,
        \end{align*}
implying usefulness of 
$Y^{(2)},$ $X_{(1)}$ and $X_{(1)}^{(2)}$ in \Equation~(\ref{eqn:tvav}) under 
the assumption that $F$ is embedded in both up- and downstream contexts as 
in \Figure~\ref{fig:dags}.
A corresponding extension of \Figure~\ref{fig:tvav} for $\Y=H(G(\X))$ is 
shown in \Figure~\ref{fig:tvav_ext}. 
Data flow reversal results in crossing edges. 
It
yields the necessary data dependences as a consequence of paths connecting $\dot{\bf c}$ with $X_{(1)}.$ The solid edges contribute to the previously 
investigated second-order term.
\end{proof}
A dense Hessian is computed by setting $Y_{(1)}=I_m,$ $X^{(2)}=I_n,$ and $Y^{(2)}_{(1)}=0.$ The corresponding Jacobian appears in
both $Y^{(2)}$ and $X_{(1)}.$ The wall-clock time scales
as ${\mathcal O}(m \cdot n \cdot \ERT(F)).$ 
Potential symmetry of the Hessian is not exploited in the implementations of 
these four combinations of scalar and vector modes considered here.
Still, the performance
of VTVA can be expected to be superior to STST with exploitation of symmetry if
$n \gg 2 \cdot m.$ 
Refer to \Listing~\ref{lst:vtva} in Appendix~\ref{app:2} for an implementation with \lstinline{ad.h}.
Corresponding equations for the STSA, STVA, and VTSA scenarios follow
immediately as special cases of \Equation~(\ref{eqn:tvav}).
Scalar tangents and/or adjoints
imply the need for ranging over the corresponding standard unit vectors for the
accumulation of a dense Hessian.

\subsection{Adjoint of Tangent} 

Instantiation of the tangent type from \lstinline{ad.h} with the adjoint
type instantiated with a built-in floating-point type yields scalar adjoint of
scalar tangent (SAST; for example, using the abbreviated type definitions from
\Section~\ref{ssec:t} and \Section~\ref{ssec:a}, \lstinline{T_t<A_t<float>>}) programs
as well as the corresponding VAVT, VAST and SAVT variants. We prove
correctness of
VAVT, thereby also establishing the correctness of the other three scenarios.
Again, the usefulness of all computed values is shown.
\begin{figure}
\begin{center}
\begin{tikzpicture}[scale=1,transform shape]
\begin{pgfscope}
	\node (bc) at (3.5,7.5) {$\bar{\bf c}_{\mu_2} \in \R^{m_{(2)}}$};
\node (x) at (0,0) {$\X_{i_2} \in \R^n$};
\node (y) at (0,5) {$\Y_j \in \R^m~[F]$};
	\node (dF) at (3.5,2.5) {$F'_{j,i_1} \in \R^{m \times n}$};
\node (X_t) at (7,0) {$X_{i_1,\nu_1}^{(1)} \in \R^{n \times n^{(1)}}$};
\node (Y_t) at (7,5) {$Y_{j,\nu_1}^{(1)} \in \R^{m \times n^{(1)}}~[\cdot]$};
\end{pgfscope}
\begin{scope}[-latex]
	\draw (x) -- (y) node[midway,left] {\color{blue}$F'_{j,i_2} \in \R^{m \times n}$};
	\draw (x) -- (dF) node[midway,right,xshift=+2mm] {\color{blue}$F''_{j,i_1,i_2} \in \R^{m \times n \times n}$};
\draw (dF) -- (Y_t) node[midway,left] {\color{blue}$X_{i_1,\nu_1}^{(1)} \in \R^{n \times n^{(1)}}$};
	\draw (X_t) -- (Y_t) node[midway,right] {\color{blue}$F'_{j,i_1} \in \R^{m \times n}$};
\draw (y) --(bc) node[midway,left,xshift=-2mm] {\color{purple}$Y_{(2)_{\mu_2,j}} \in \R^{m_{(2)} \times m}$};
\draw (Y_t) -- (bc) node[midway,right,xshift=+2mm] {\color{purple}$Y^{(1)}_{(2)_{\mu_2,j,\nu_1}} \in \R^{m_{(2)} \times m \times n^{(1)}}$};
\end{scope}
\end{tikzpicture}
\vspace{5mm} \\
\begin{tikzpicture}
  \begin{pgfscope}
          \node (1) at (3,4) {$\texttt{T\_t<A\_t<}\texttt{T},m_{(2)}\texttt{>},n^{(1)}\texttt{>}$};
    \node (2) at (1.5,2) {$\texttt{A\_t<}\texttt{T},m_{(2)}\texttt{>}$};
          \node (3) at (4.5,2) {$\texttt{A\_t<}\texttt{T},m_{(2)}\texttt{>}$};
          \node (4) at (-1.5,0) {$\V \in \texttt{T}$};
          \node (5) at (1.5,0) {$V_{(2)} \in \texttt{T}^{m_{(2)}}$};
          \node (6) at (4.5,0) {$V^{(1)} \in \texttt{T}^{n^{(1)}}$};
	  \node (7) at (7.5,0) {$V^{(1)}_{(2)} \in \texttt{T}^{n^{(1)} \times m_{(2)} }$};
  \end{pgfscope}
  \begin{scope}[-latex]
          \draw (1) -- (2) node[midway,left] {\tt \footnotesize .value()};
          \draw (1) -- (3) node[midway,right] {\tt \footnotesize .tangent()};
          \draw (2) -- (4) node[near end,left] {\tt \footnotesize .value()};
          \draw (2) -- (5) node[near end,left] {\tt \footnotesize .adjoint()};
          \draw (3) -- (6) node[near end,right] {\tt \footnotesize .value()};
          \draw (3) -- (7) node[near end,right] {\tt \footnotesize .adjoint()};
  \end{scope}
\end{tikzpicture} 
\end{center}
\caption{Vector adjoint DAG of first-order vector tangent of $\Y=F(\X)$ and layout of vector adjoint of vector tangent data type.} \label{fig:avtv}
\end{figure}
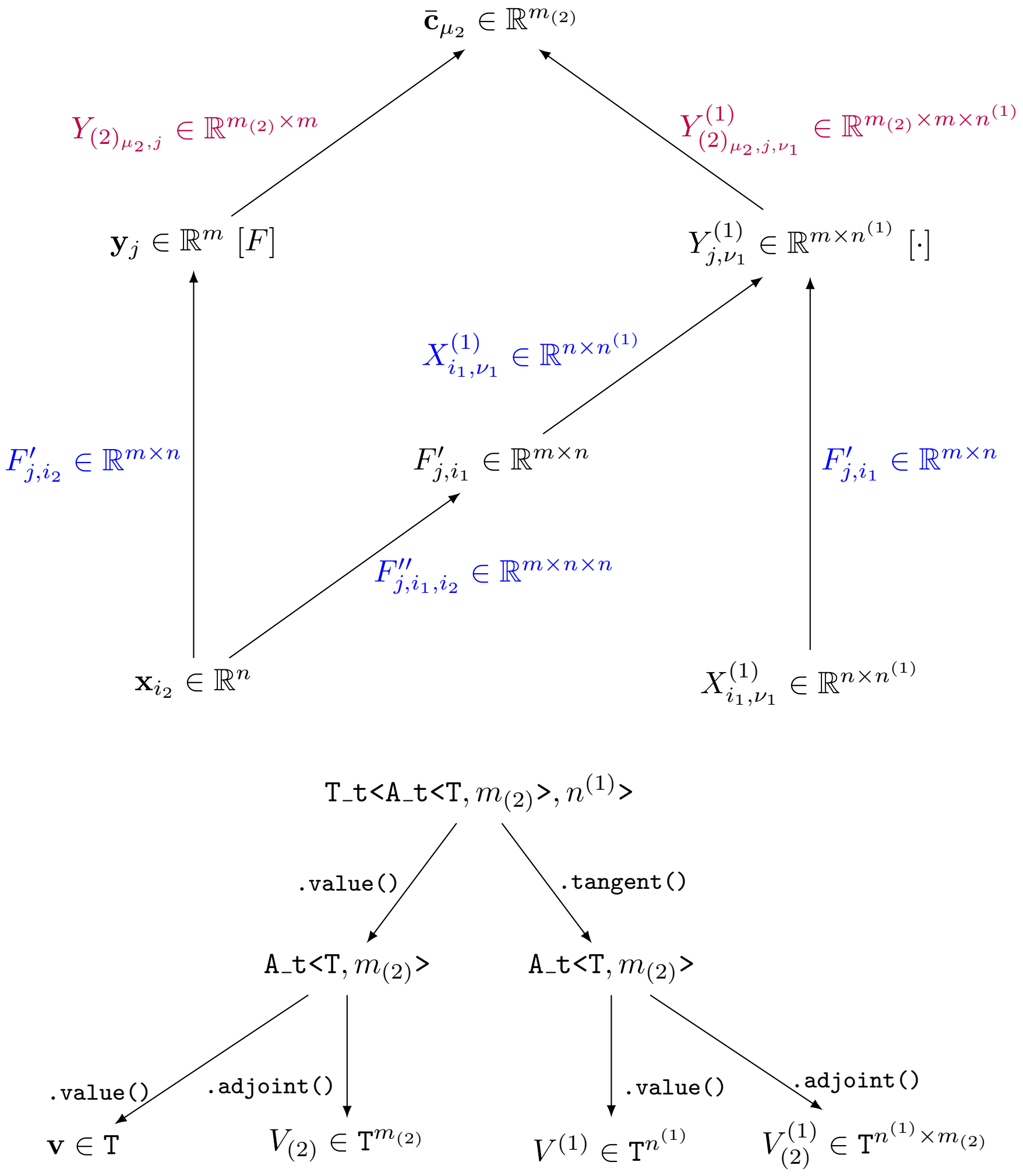

\begin{lemma} \label{lem:avtv}
The application of vector adjoint AD to a vector tangent program
$$
\begin{pmatrix}
\Y \\
Y^{(1)}
\end{pmatrix}
=
F^{(1)}\left (\X,X^{(1)} \right )
$$
yields the {\em vector adjoint of vector tangent program}
\begin{align*}
F^{(1)}_{(2)} &: \R^n \times \R^{n \times n^{(1)}}
\times \R^{m_{(2)} \times m}
\times \R^{m_{(2)} \times m \times n^{(1)}} \\
&\quad \rightarrow \R^m \times \R^{m \times n^{(1)}} \times \R^{m_{(2)} \times n}
\times \R^{m_{(2)} \times n \times n^{(1)}} : \\
\begin{pmatrix}
\Y \\
Y^{(1)} \\ 
X_{(2)} \\ 
X_{(2)}^{(1)} 
\end{pmatrix} &= F^{(1)}_{(2)}\left (\X,X^{(1)},Y_{(2)},Y^{(1)}_{(2)} \right )
\end{align*}
defined by
\begin{equation} \label{eqn:avtv}
\begin{split}
\Y&=F(\X) \\
	Y^{(1)}_{j,\nu_1}&= F'_{j,i_1} \cdot X^{(1)}_{i_1,\nu_1} \\
	X_{(2)\mu_2,i_2}&= F''_{j,i_1,i_2}\cdot X^{(1)}_{i_1,\nu_1} \cdot Y^{(1)}_{(2)\mu_2,j,\nu_1} + F'_{j,i_2} \cdot Y_{(2)\mu_2,j} \\
	X^{(1)}_{(2)\mu_2,i_1,\nu_1} &= F'_{j,i_1} \cdot Y^{(1)}_{(2)\mu_2,j,\nu_1} \; .
\end{split}
\end{equation}
\end{lemma}
\begin{figure}
\begin{center}
\begin{tikzpicture}[scale=1,transform shape]
\begin{pgfscope}
	\node (bc) at (3.5,12.5) {$\bar{\bf c}_{\mu_2} \in \R^{m_{(2)}}$};
\node (x) at (0,0) {$\X_{i_2} \in \R^n$};
\node (z) at (0,5) {$\Z_{k_2} \in \R^p~[G]$};
\node (y) at (0,10) {$\Y_j \in \R^m~[H]$};
	\node (dG) at (3.5,2.5) {$G'_{k_1,i_1} \in \R^{p \times n}$};
	\node (dH) at (3.5,7.5) {$H'_{j,k_1} \in \R^{m \times p}$};
\node (X_t) at (7,0) {$X_{i_1,\nu_1}^{(1)} \in \R^{n \times n^{(1)}}$};
\node (Z_t) at (7,5) {$Z_{k_1,\nu_1}^{(1)} \in \R^{p \times n^{(1)}}~[\cdot]$};
\node (Y_t) at (7,10) {$Y_{j,\nu_1}^{(1)} \in \R^{m \times n^{(1)}}~[\cdot]$};
\end{pgfscope}
\begin{scope}[-latex]
	\draw (x) -- (z) node[midway,left] {\color{blue}$G'_{k_2,i_2} \in \R^{p \times n}$};
	\draw[dashed] (z) -- (y) node[midway,left] {\color{blue}$H'_{j,k_2} \in \R^{m \times p}$};
	\draw (x) -- (dG) node[midway,right,xshift=+3mm] {\color{blue}$G''_{k_1,i_1,i_2} \in \R^{p \times n \times n}$};
	\draw (z) -- (dH) node[midway,right,xshift=+3mm] {\color{blue}$H''_{j,k_1,k_2} \in \R^{m \times p \times p}$};
\draw (dG) -- (Z_t) node[midway,left] {\color{blue}$X_{i_1,\nu_1}^{(1)} \in \R^{n \times n^{(1)}}$};
\draw (dH) -- (Y_t) node[midway,left] {\color{blue}$Z_{k_1,\nu_1}^{(1)} \in \R^{p \times n^{(1)}}$};
	\draw[dashed] (X_t) -- (Z_t) node[midway,right] {\color{blue}$G'_{k_1,i_1} \in \R^{p \times n}$};
	\draw (Z_t) -- (Y_t) node[midway,right] {\color{blue}$H'_{j,k_1} \in \R^{m \times p}$};
\draw[dashed] (y) --(bc) node[midway,left,xshift=-2mm] {\color{purple}$Y_{(2)_{\mu_2,j}} \in \R^{m_{(2)} \times m}$};
\draw (Y_t) -- (bc) node[midway,right,xshift=+2mm] {\color{purple}$Y^{(1)}_{(2)_{\mu_2,j,\nu_1}} \in \R^{m_{(2)} \times m \times n^{(1)}}$};
\end{scope}
\end{tikzpicture}
\end{center}
\caption{Vector adjoint DAG of first-order vector tangent of $\Y=H(G(\X)).$} \label{fig:avtv_ext}
\end{figure}
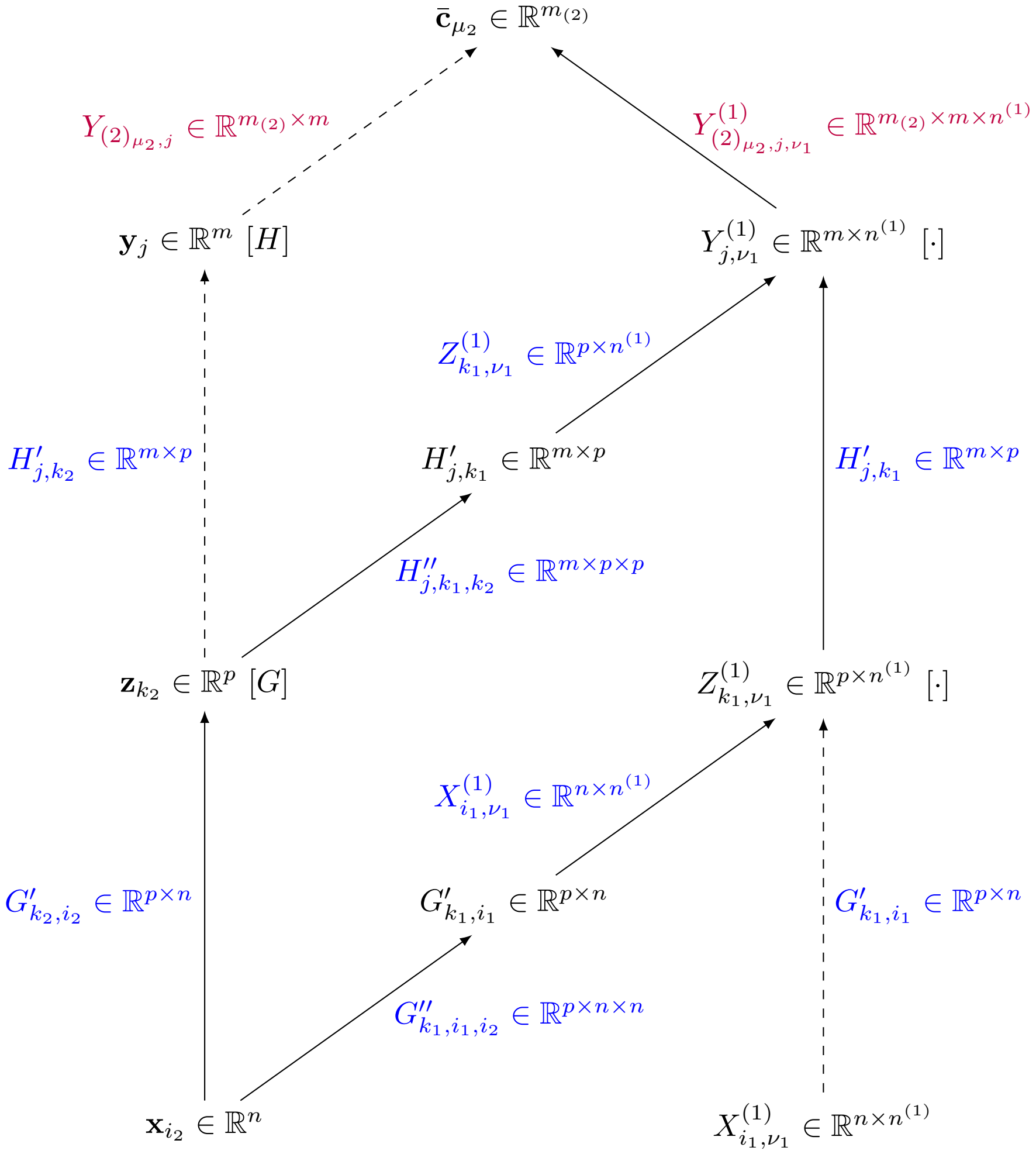
\begin{proof}
Correctness
follows from the chain rule of differentiation as illustrated in \Figure~\ref{fig:avtv}.
The tangent program is embedded in a downstream context with output $\bar{\bf c}$
with $\bar{\bf c}=\bar{\bf c}(\Y,Y^{(1)})$ assumed to
be differentiable with Jacobian $(Y_{(2)}~Y^{(1)}_{(2)}).$
Multiplication of elemental Jacobians along
paths followed by adding the results of
parallel paths as in \Equation~(\ref{eqn:cr_dag}) yields \Equation~(\ref{eqn:avtv}).

Consider the differentiable program $\Y=F(\X)=H(G(\X))$ composed of
differentiable subprograms $\Y=H(\Z)$ and $\Z=G(\X).$
Usefulness of $Z^{(1)}$ (and, hence, of $Y^{(1)}$ in 
\Equation~(\ref{eqn:avtv})), $Z_{(2)}$ 
(and, hence, of $X_{(2)}$), 
and $X^{(1)}_{(2)}$ is established analogously to the derivations in
{\sc Lemmas}~\ref{lem:vtvt} and \ref{lem:vtva}. 
A corresponding extension of \Figure~\ref{fig:avtv}
yields the necessary data dependences as a consequence of paths connecting 
$\X$ and $X^{(1)}$ with $\bar{\bf c};$ see \Figure~\ref{fig:avtv_ext}.
	The second-order term is verified to be equal to 
 \begin{align*}
                &F''_{j,i_1,i_2} \cdot X^{(1)}_{i_1,\nu_1} \cdot Y^{(1)}_{(2) \mu_2, j, \nu_1} 
\\
                &\; = H''_{j,k_1,k_2}\cdot G'_{k_1,i_1} \cdot G'_{k_2,i_2} \cdot X^{(1)}_{i_1,\nu_1} \cdot Y^{(1)}_{(2) \mu_2, j, \nu_1}  
+H'_{j,k_1} \cdot G''_{k_1,i_1,i_2} \cdot X^{(1)}_{i_1,\nu_1} \cdot Y^{(1)}_{(2) \mu_2, j, \nu_1} \\
&\; =
                \underset{=Z_{(2)\mu_2, k_2}~\text{at}~Y_{(2)\mu_2,j}=0
                }{\underbrace{
                H''_{j,k_1,k_2}
                \cdot 
                \underset{=Z^{(1)}_{k_1, \nu_1}}{\underbrace{
                G'_{k_1,i_1}
                \cdot X^{(1)}_{i_1, \nu_1}
}}\cdot Y^{(1)}_{(2) \mu_2, j, \nu_1} }}
                \cdot G'_{k_2,i_2}
                +
                \underset{=Z^{(1)}_{(2) \mu_2,k_1,\nu_1}}{\underbrace{
                H'_{j,k_1} \cdot
                Y^{(1)}_{(2) \mu_2,j,\nu_1}}} \cdot
                G''_{k_1,i_1,i_2}
                \cdot X^{(1)}_{i_1, \nu_1}
 \; .
        \end{align*}
\end{proof}

\Equation~(\ref{eqn:avtv}) features {\em potentially redundant vectorization} in the 
dimension indexed by $\nu_1,$ which is
shared by the two factors $X^{(1)}_{i_1,\nu_1}$ and 
$Y^{(1)}_{(2)\mu_2,j,\nu_1}.$ 
For the accumulation of full derivative tensors using standard unit seeds, 
this contraction may induce unnecessary computational overhead.
Elimination of the redundant 
dimension
yields the vector adjoint of scalar tangent (VAST) program
\begin{equation} \label{eqn:vast}
\begin{split}
\Y&=F(\X) \\
	\Y^{(1)}_{j,\cancel{\nu_1}}&= F'_{j,i_1} \cdot \X^{(1)}_{i_1,\cancel{\nu_1}} \\
	X_{(2)\mu_2,i_2}&= F''_{j,i_1,i_2}\cdot \X^{(1)}_{i_1,\cancel{\nu_1}} \cdot Y^{(1)}_{(2)\mu_2,j,\cancel{\nu_1}} + F'_{j,i_2} \cdot Y_{(2)\mu_2,j} \\
	X^{(1)}_{(2)\mu_2,i_1,\cancel{\nu_1}} &= F'_{j,i_1} \cdot Y^{(1)}_{(2)\mu_2,j,\cancel{\nu_1}} \; ,
\end{split}
\end{equation}
which can be used to accumulate 
a dense Hessian 
by setting $Y^{(1)}_{(2)}=I_m,$ $Y_{(2)}=0,$ 
and by letting
$\X^{(1)}$ range over the standard unit vectors in $\R^n.$ 
The Jacobian appears in $X^{(1)}_{(2)}$ and, column-wise,
in $\Y^{(1)}.$ The wall-clock time of Hessian accumulation in
VAST mode scales as ${\mathcal O}(m \cdot n \cdot \ERT(F)),$ which 
has the same asymptotic complexity as VTVA mode. Potential differences
in the actual wall-clock time are typically due to details of the
underlying implementation.

\subsection{Adjoint of Adjoint}

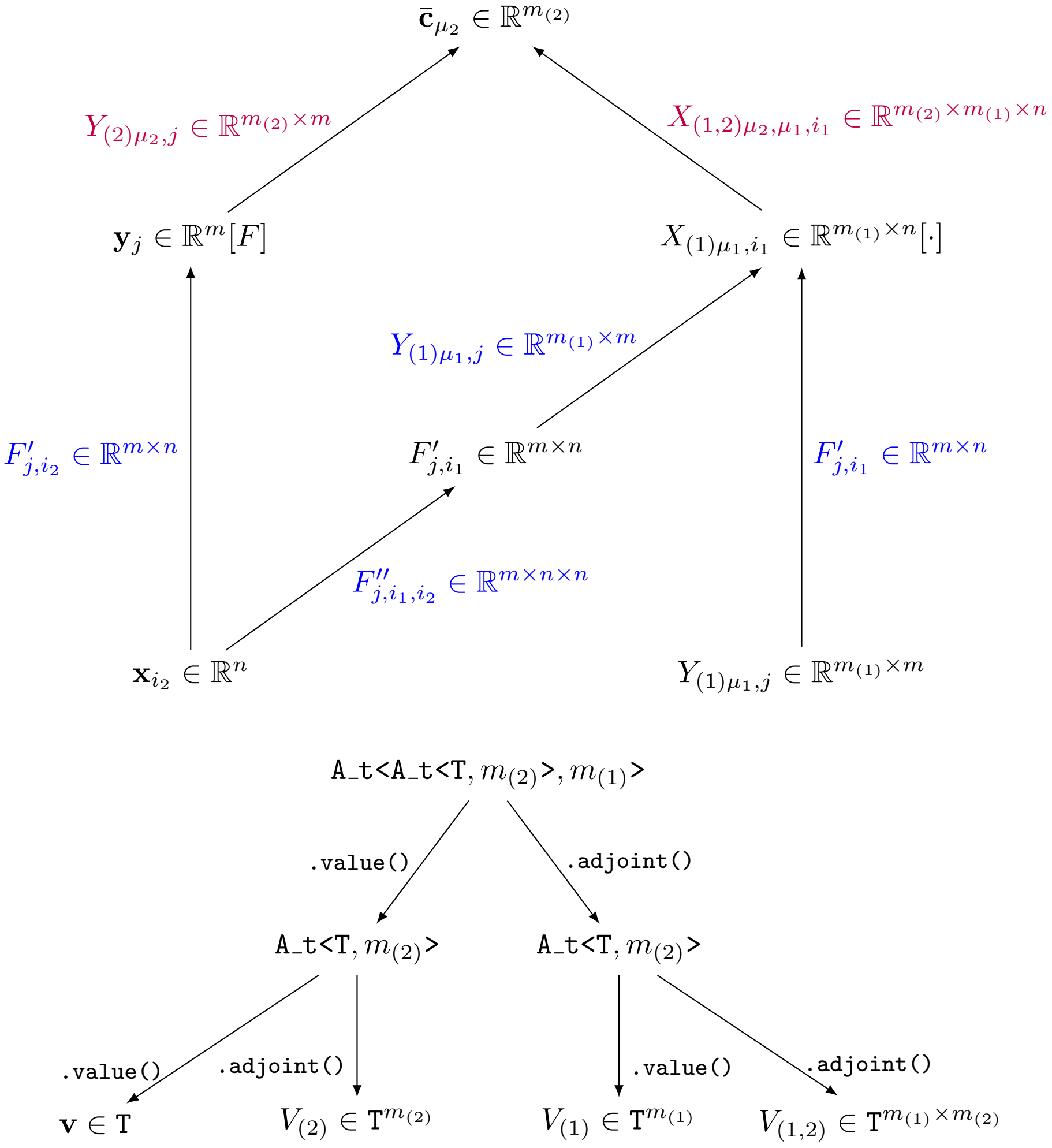
\begin{figure}
\begin{center}
\begin{tikzpicture}[scale=1,transform shape]
\begin{pgfscope}
\node (t) at (3.5,7.5) {$\bar{\bf c}_{\mu_2} \in \R^{m_{(2)}}$};
\node (x) at (0,0) {$\X_{i_2} \in \R^n$};
\node (dF) at (3.5,2.5) {$F'_{j,i_1} \in \R^{m \times n}$};
\node (x1o) at (7,5) {$X_{(1)\mu_1,i_1} \in \R^{m_{(1)} \times n} [\cdot]$};
\node (y1i) at (7,0) {$Y_{(1)\mu_1,j} \in \R^{m_{(1)} \times m}$};
\node (y) at (0,5) {$\Y_j \in \R^m [F]$};
\end{pgfscope}
\begin{scope}[-latex]
\draw (x1o) -- (t) node[midway,right,xshift=+1mm,yshift=+1mm] {\color{purple}$X_{(1,2)\mu_2,\mu_1,i_1} \in \R^{m_{(2)} \times m_{(1)} \times n}$};
\draw (y) -- (t) node[midway,left] {\color{purple}$Y_{(2)\mu_2,j} \in \R^{m_{(2)} \times m}$};
\draw (x) -- (y) node[midway,left] {\color{blue}$F'_{j,i_2} \in \R^{m \times n}$};
\draw (x) -- (dF) node[midway,right,xshift=0mm,yshift=-2mm] {\color{blue}$F''_{j,i_1,i_2} \in \R^{m \times n \times n}$};
\draw (dF) -- (x1o) node[midway,left] {\color{blue}$Y_{(1)\mu_1,j} \in \R^{m_{(1)} \times m}$};
\draw (y1i) -- (x1o) node[midway,right] {\color{blue}$F'_{j,i_1} \in \R^{m \times n}$};
\end{scope}
\end{tikzpicture}
\vspace{5mm} \\
\begin{tikzpicture}
  \begin{pgfscope}
          \node (1) at (3,4) {$\texttt{A\_t<A\_t<}\texttt{T},m_{(2)}\texttt{>},m_{(1)}\texttt{>}$};
    \node (2) at (1.5,2) {$\texttt{A\_t<}\texttt{T},m_{(2)}\texttt{>}$};
          \node (3) at (4.5,2) {$\texttt{A\_t<}\texttt{T},m_{(2)}\texttt{>}$};
          \node (4) at (-1.5,0) {$\V \in \texttt{T}$};
          \node (5) at (1.5,0) {$V_{(2)} \in \texttt{T}^{m_{(2)}}$};
          \node (6) at (4.5,0) {$V_{(1)} \in \texttt{T}^{m_{(1)}}$};
          \node (7) at (7.5,0) {$V_{(1,2)} \in \texttt{T}^{m_{(1)} \times m_{(2)} }$};
  \end{pgfscope}
  \begin{scope}[-latex]
          \draw (1) -- (2) node[midway,left] {\tt \footnotesize .value()};
          \draw (1) -- (3) node[midway,right] {\tt \footnotesize .adjoint()};
          \draw (2) -- (4) node[near end,left] {\tt \footnotesize .value()};
          \draw (2) -- (5) node[near end,left] {\tt \footnotesize .adjoint()};
          \draw (3) -- (6) node[near end,right] {\tt \footnotesize .value()};
          \draw (3) -- (7) node[near end,right] {\tt \footnotesize .adjoint()};
  \end{scope}
\end{tikzpicture} 
\end{center}
\caption{Vector adjoint DAG of first-order vector adjoint of $\Y=F(\X)$ and layout of vector adjoint of vector adjoint data type.} \label{fig:avav}
\end{figure}
Instantiation of the adjoint type from \lstinline{ad.h} with the adjoint
type instantiated with a built-in floating-point type yields scalar adjoint of
scalar adjoint (SASA; for example, using the abbreviated type definition from
\Section~\ref{ssec:a}, \lstinline{A_t<A_t<float>>}) programs
as well as the corresponding VAVA, VASA and SAVA variants. We prove
correctness of
VAVA, thereby also establishing the correctness of the other three scenarios.
Again, the usefulness of all computed values is shown.
\begin{lemma} \label{lem:avav}
The application of vector adjoint AD to a vector adjoint program
$$
\begin{pmatrix}
\Y \\
X_{(1)}
\end{pmatrix}
=
F_{(1)}\left (\X,Y_{(1)} \right )
$$
yields the {\em vector adjoint of vector adjoint program}
\begin{align*}
F_{(1,2)} &: \R^n \times \R^{m_{(1)} \times m}
\times \R^{m_{(2)} \times m}
\times \R^{m_{(2)} \times m_{(1)} \times n} \\
&\quad \rightarrow \R^m \times \R^{m_{(1)} \times n} \times \R^{m_{(2)} \times n}
\times \R^{m_{(2)} \times m_{(1)} \times m} : \\
\begin{pmatrix}
\Y \\
X_{(1)} \\ 
X_{(2)} \\
Y_{(1,2)} 
\end{pmatrix} &= F_{(1,2)}\left (\X,Y_{(1)},Y_{(2)},X_{(1,2)} \right )
\end{align*}
defined by
\begin{equation} \label{eqn:vava}
\begin{split}
\Y&=F(\X) \\
X_{(1)\mu_1,i_1}&= F'_{j,i_1} \cdot Y_{(1)\mu_1,j} \\
X_{(2)\mu_2,i_2}&= F'_{j,i_2} \cdot Y_{(2)\mu_2,j}+F''_{j,i_1,i_2} \cdot Y_{(1)\mu_1,j} \cdot X_{(1,2)\mu_2,\mu_1,i_1} \\
Y_{(1,2)\mu_2,\mu_1,j}&= F'_{j,i_1} \cdot X_{(1,2)\mu_2,\mu_1,i_1} \; .
\end{split}
\end{equation}
\end{lemma}
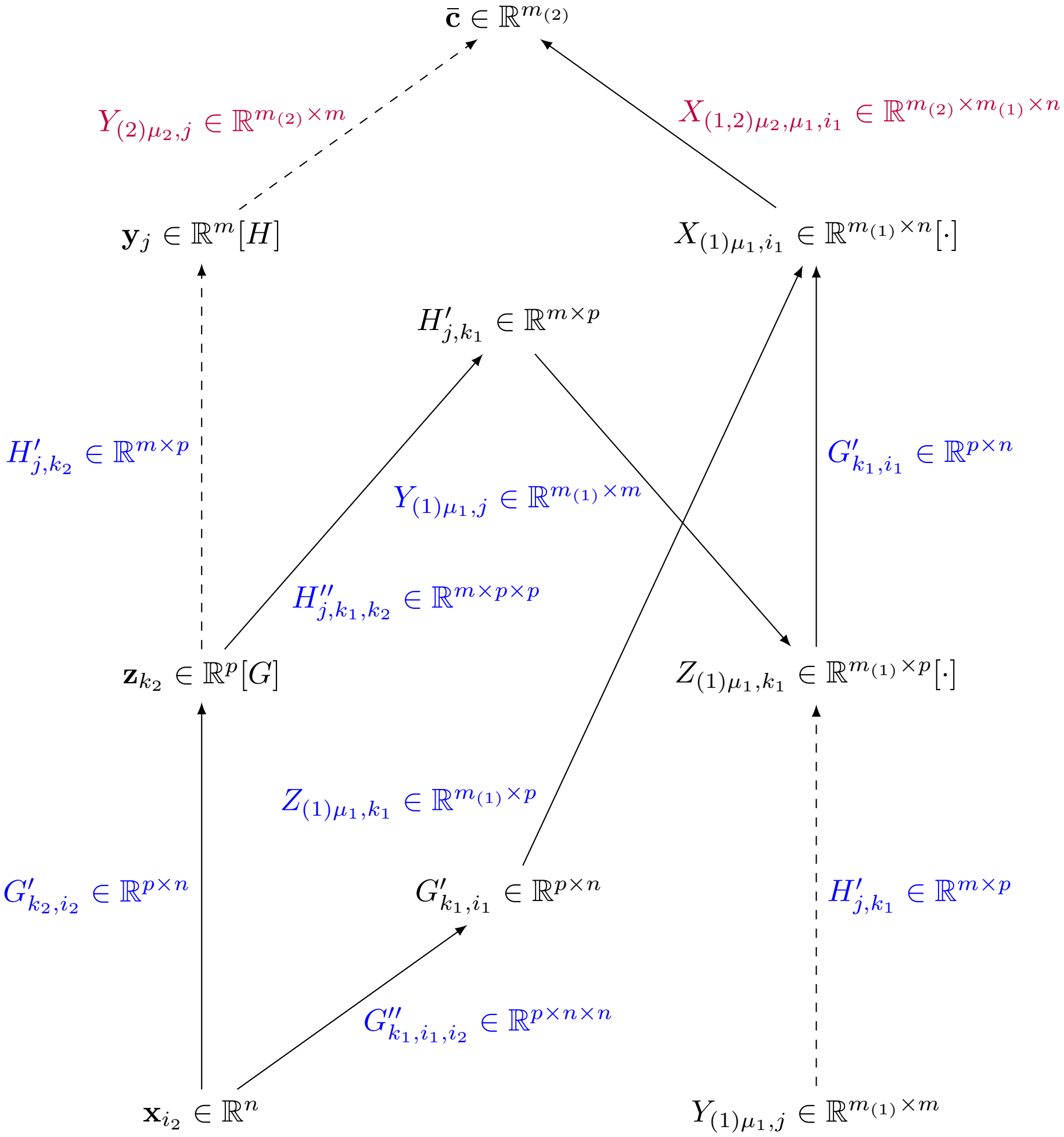
\begin{figure}
\begin{center}
\begin{tikzpicture}[scale=1,transform shape]
\begin{pgfscope}
\node (t) at (3.5,12.5) {$\bar{\bf c} \in \R^{m_{(2)}}$};
\node (x) at (0,0) {$\X_{i_2} \in \R^n$};
\node (y1i) at (7,0) {$Y_{(1)\mu_1,j} \in \R^{m_{(1)} \times m}$};
\node (dG) at (3.5,2.5) {$G'_{k_1,i_1} \in \R^{p \times n}$};
\node (z1o) at (7,5) {$Z_{(1)\mu_1,k_1} \in \R^{m_{(1)} \times p} [\cdot]$};
\node (z) at (0,5) {$\Z_{k_2} \in \R^p [G]$};
\node (dH) at (3.5,9) {$H'_{j,k_1} \in \R^{m \times p}$};
\node (x1o) at (7,10) {$X_{(1)\mu_1,i_1} \in \R^{m_{(1)} \times n} [\cdot]$};
\node (y) at (0,10) {$\Y_j \in \R^m [H]$};
\end{pgfscope}
\begin{scope}[-latex]
\draw (x1o) -- (t) node[midway,right,xshift=+1mm,yshift=+1mm] {\color{purple}$X_{(1,2)\mu_2,\mu_1,i_1} \in \R^{m_{(2)} \times m_{(1)} \times n}$};
\draw[dashed] (y) -- (t) node[midway,left] {\color{purple}$Y_{(2)\mu_2,j} \in \R^{m_{(2)} \times m}$};
\draw (x) -- (z) node[midway,left] {\color{blue}$G'_{k_2,i_2} \in \R^{p \times n}$};
\draw[dashed] (z) -- (y) node[midway,left] {\color{blue}$H'_{j,k_2} \in \R^{m \times p}$};
\draw (z) -- (dH) node[near start,right,yshift=-3mm, xshift=-1mm] {\color{blue}$H''_{j,k_1,k_2} \in \R^{m \times p \times p}$};
\draw (x) -- (dG) node[midway,right,xshift=0mm,yshift=-2mm] {\color{blue}$G''_{k_1,i_1,i_2} \in \R^{p \times n \times n}$};
\draw (dG) -- (x1o) node[near start,left,xshift=-.5cm,yshift=-1cm] {\color{blue}$Z_{(1)\mu_1,k_1} \in \R^{m_{(1)} \times p}$};
\draw (dH) -- (z1o) node[midway,left,xshift=-1mm] {\color{blue}$Y_{(1)\mu_1,j} \in \R^{m_{(1)} \times m}$};
\draw[dashed] (y1i) -- (z1o) node[midway,right] {\color{blue}$H'_{j,k_1} \in \R^{m \times p}$};
\draw (z1o) -- (x1o) node[midway,right] {\color{blue}$G'_{k_1,i_1} \in \R^{p \times n}$};
\end{scope}
\end{tikzpicture}
\end{center}
\caption{Vector adjoint DAG of first-order vector adjoint of $\Y=H(G(\X)).$} \label{fig:avav_ext}
\end{figure}
\begin{proof}
Correctness
follows from the chain rule of differentiation as illustrated in \Figure~\ref{fig:avav}.
The adjoint program is embedded in a downstream context with output $\bar{\bf c}$
with $\bar{\bf c}=\bar{\bf c}(\Y,X_{(1)})$ assumed to
be differentiable with Jacobian $(Y_{(2)}~X_{(1,2)}).$
Multiplication of elemental Jacobians along
paths followed by adding the results of
parallel paths as in \Equation~(\ref{eqn:cr_dag}) yields \Equation~(\ref{eqn:vava}).

Consider the differentiable program $\Y=F(\X)=H(G(\X))$ composed of
differentiable subprograms $\Y=H(\Z)$ and $\Z=G(\X).$
Usefulness of $Z_{(1)}$ (and, hence, of $X_{(1)}$ in
\Equation~(\ref{eqn:vava})), $Z_{(2)}$
(and, hence, of $X_{(2)}$),
and $Z_{(1,2)}$ (and, hence, of $Y_{(1,2)}$) is established analogously to the derivations in the proofs for the VTVT, VTVA, and VAVT modes.
A corresponding extension of \Figure~\ref{fig:avav}
yields the necessary data dependences as a consequence of paths connecting
$\X$ and $Y_{(1)}$ with $\bar{\bf c};$ see \Figure~\ref{fig:avav_ext}.
The second-order term is verified to be equal to
 \begin{align*}
                &F''_{j,i_1,i_2} \cdot Y_{(1) \mu_1,j} \cdot X_{(1,2) \mu_2, \mu_1, i_1} 
\\
                &\quad = H''_{j,k_1,k_2}\cdot G'_{k_1,i_1} \cdot G'_{k_2,i_2} \cdot Y_{(1) \mu_1,j} \cdot X_{(1,2) \mu_2, \mu_1, i_1} 
\\ &\qquad +H'_{j,k_1} \cdot G''_{k_1,i_1,i_2} \cdot Y_{(1) \mu_1,j} \cdot X_{(1,2) \mu_2, \mu_1, i_1}  \\
&\quad =
                \underset{=Z_{(2)\mu_2, k_2}~\text{at}~Y_{(2)\mu_2,j}=0
                }{\underbrace{
                H''_{j,k_1,k_2}
                \cdot {Y}_{{{(1)}}_{\mu_1,j}} \cdot
                \underset{=Z_{(1,2) \mu_2, \mu_1, k_1}}{\underbrace{
                G'_{k_2,i_2}
                \cdot X_{(1,2) \mu_2, \mu_1, i_1}
}}}}
                \cdot G'_{k_1,i_1}
                \\&\qquad +
                \underset{=Z_{(1)\mu_1,k_1}}{\underbrace{
                H'_{j,k_1} \cdot
                Y_{(1) \mu_1,j}}} \cdot
                G''_{k_1,i_1,i_2}
                \cdot X_{(1,2) \mu_2, \mu_1, i_1}
 \; .
        \end{align*}
Data flow reversal yields the crossing edges in
\Figure~\ref{fig:avav_ext}. 
\end{proof}
Analogous to VAVT mode, 
\Equation~(\ref{eqn:vava}) features potentially redundant vectorization in 
the dimension indexed by $\mu_1$ and 
shared by $Y_{(1)\mu_1,j}$ and 
$X_{(1,2)\mu_2,\mu_1,i_1}.$ Elimination of the redundant 
dimension
yields the vector adjoint of scalar adjoint program
\begin{equation} \label{vasa}
\begin{split}
\Y&=F(\X) \\
\X_{(1)\cancel{\mu_1},i_1}&= F'_{j,i_1} \cdot \Y_{(1)\cancel{\mu_1},j} \\
Y_{(1,2)\mu_2,\cancel{\mu_1},j}&= F'_{j,i_1} \cdot X_{(1,2)\mu_2,\cancel{\mu_1},i_1} \\
X_{(2)\mu_2,i_2}&= F'_{j,i_2} \cdot Y_{(2)\mu_2,j}+F''_{j,i_1,i_2} \cdot \Y_{(1)\cancel{\mu_1},j} \cdot X_{(1,2)\mu_2,\cancel{\mu_1},i_1} \; ,
\end{split}
\end{equation}
which can be used to accumulate
a dense Hessian by 
setting $X_{(1,2)}=I_n$ and $Y_{(2)}=0,$ 
and by letting
$\Y_{(1)}$ range over the standard unit vectors in $\R^m.$ 
The Jacobian appears in $Y_{(1,2)}$ and, row-wise,
in $\X_{(1)}.$
The wall-clock time of Hessian accumulation in
VASA mode scales as ${\mathcal O}(n \cdot m \cdot \ERT(F)).$ The need for
repeated 
data flow reversal typically induces a non-negligible overhead, which makes
VASA mode unsuitable for Hessian accumulation in most real-world scenarios.

\section{Symbolic Differentiation Rules} \label{sec:3}

Higher derivative models can be derived by application of two 
rewrite rules to be formalized in Lemma~\ref{lem:1} for tangent and
in Lemma~\ref{lem:2} for adjoint modes.
Therefore, derivatives of sufficiently smooth
[primal] programs $$F : \R^n \rightarrow \R^m : \quad \Y=F(\X)$$
are written as sequences of increments of the following form
\begin{equation} \label{eqn:inc}
        L^{(T_L)}_{(A_L)J_L} \inc F^{[\omega]}_{J_F} \cdot \prod_{\alpha=1}^{\omega} R_{\alpha(A_{R_\alpha})J_{R_\alpha}}^{(T_{R_\alpha})} \; ,
\end{equation}
where
                $T_*$ are lists of orders of differentiation performed in tangent mode;
                $A_*$ are lists of orders of differentiation performed in adjoint mode;
                $i$ is the domain index (of the input vector $\X=\X_i \in \R^n$ of the primal program);
                $j$ is the range index (of the output vector $\Y=\Y_j \in \R^m$ of the primal program);
                $J_*$ are lists of indices of the respective tensors;
                $F^{[\omega]}_{J_F}$ is the $\omega$-th derivative tensor\footnote{$F' \equiv F^{[1]}$ and $F'' \equiv F^{[2]}.$ The use of additional primes to denote higher derivative tensors tends to become harder to read.} of $F$ evaluated at $\X$;
                $L^{(T_L)}_{(A_L)J_L}$ and $R_{\alpha(A_{R_\alpha})J_{R_\alpha}}^{(T_{R_\alpha})},$ $1 \leq \alpha\leq \omega,$ are tensors of directions (of [vector] tangents or of [vector] adjoints) occurring on the left ($L$) or on the right ($R$) of the incremental assignment.

The first-order vector tangent and adjoint models serve as baselines for
the recursive rewrite rules.
By setting $\omega=1$ in \Equation~(\ref{eqn:inc}), we obtain the first-order tangent $$Y^{(1)}_{j,\nu_1} \inc F^{[1]}_{j,i_1} \cdot X^{(1)}_{i_1,\nu_1}\; ,$$
		where 
                        $L=Y,$ $T_L=1$, $A_L=\varnothing$,\footnote{Brackets around empty lists are omitted.} $J_L=j,\nu_1;$
                        $R_1=X,$ $T_{R_1}=1$, $A_{R_1}=\varnothing$, $J_{R_1}=i_1,\nu_1;$
                        $J_{F}=j,i_1.$
This incremental formulation of vector tangent AD is equivalent to the
second equation in \Equation~(\ref{eqn:tv}) under the assumption that 
$Y^{(1)}_{j,\nu_1}=0$ initially.
Repeated differentiation wrt. $\X$ requires the domain index to become 
subindexed by the order of differentiation ($i [=i_0] \rightarrow i_1$).
For $\omega=1$ in \Equation~(\ref{eqn:inc}), we obtain the first-order 
adjoint
$$
                X_{(1) \mu_1,i_1} \inc F^{[1]}_{j,i_1} \cdot Y_{(1)\mu_1,j} \; ,
                $$
		where
                        $L=X,$ $T_L=\varnothing$, $A_L=1$, $J_L=\mu_1,i_1;$
                        $R_1=Y,$ $T_{R_1}=\varnothing$, $A_{R_1}=1$, $J_{R_1}=\mu_1,j;$
                        $J_{F}=j,i_1.$
This incremental formulation of vector adjoint AD is equivalent to the
second equation in \Equation~(\ref{eqn:av}) under the assumption that 
                        $X_{(1) \mu_1,i_1}=0$ initially.
All newly introduced derivative outputs are initialized to zero once before 
the accumulation of their individual contributions. Derivative inputs retain 
their prescribed seed values.
		\begin{lemma} \label{lem:1}
The $k$-th differentiation of \Equation~(\ref{eqn:inc}) for $1\leq \omega<k$
in vector tangent mode yields
\begin{equation} \label{eqn:lem1}
\begin{split}
L^{(T_L,k)}_{(A_L)J_L,\nu_k} &\inc F^{[\omega+1]}_{J_F,i_k} \cdot \prod_{\alpha=1}^{\omega} R_{\alpha(A_{R_\alpha})J_{R_\alpha}}^{(T_{R_\alpha})} \cdot X^{(k)}_{i_k,\nu_k} \\
&\quad+ F^{[\omega]}_{J_F} \cdot \sum_{\beta=1}^{\omega} \prod_{\beta\neq \alpha=1}^{\omega} R_{\alpha(A_{R_\alpha})J_{R_\alpha}}^{(T_{R_\alpha})} \cdot R_{\beta(A_{R_\beta})J_{R_\beta},\nu_k}^{(T_{R_\beta},k)} \; , 
\end{split}
\end{equation}
where $L^{(T_L,k)}_{(A_L)J_L,\nu_k}=0$ initially.
\end{lemma}

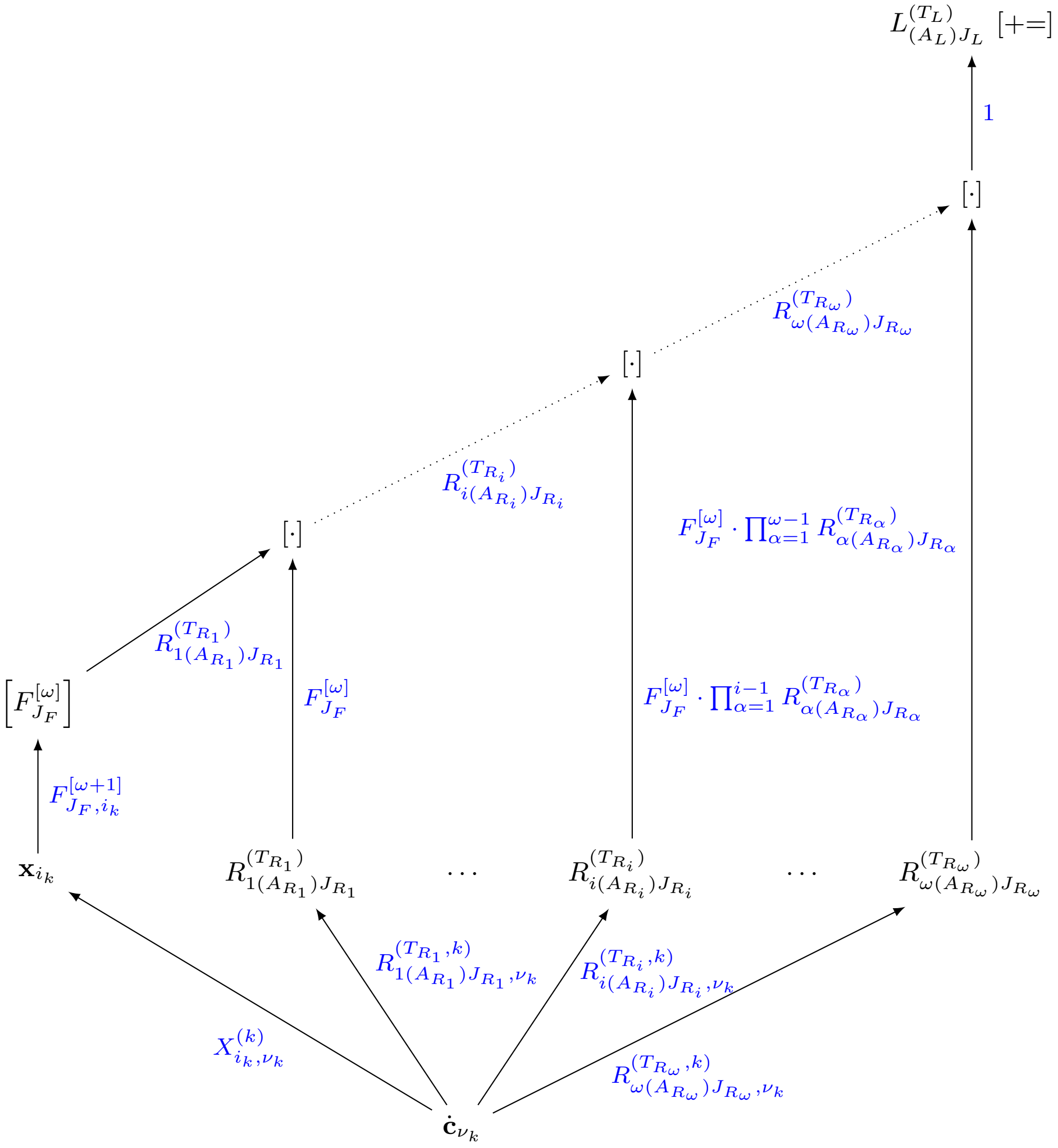
\begin{figure}
\begin{tikzpicture}[scale=1,transform shape]
\begin{pgfscope}
\node (d1) at (5,2) {\small $\ldots$};
\node (d2) at (9,2) {\small $\ldots$};
	\node (c) at (5,-1) {\small $\dot{\bf c}_{\nu_k}$};
\node (x) at (0,2) {\small $\X_{i_k}$};
\node (F) at (0,4) {\small $\left [F^{[\omega]}_{J_F}\right ]$};
\node (R1) at (3,2) {\small $R^{(T_{R_1})}_{1(A_{R_1})J_{R_1}}$};
\node (R2) at (7,2) {\small $R^{(T_{R_i})}_{i(A_{R_i})J_{R_i}}$};
\node (Ro) at (11,2) {\small $R^{(T_{R_\omega})}_{\omega(A_{R_\omega})J_{R_\omega}}$};
\node (p1) at (3,6) {\small $[\cdot]$};
\node (p2) at (7,8) {\small $[\cdot]$};
\node (p3) at (11,10) {\small $[\cdot]$};
\node (p4) at (11,12) {\small $L_{(A_{L})J_{L}}^{(T_{L})}~[\inc]$};
\end{pgfscope}
\begin{scope}[-latex]
	\draw (c) -- (x) node[midway,below,yshift=-2mm] {\footnotesize \color{blue}$X^{(k)}_{i_k,\nu_k}$};
	\draw (c) -- (R1) node[midway,right,xshift=-2mm,yshift=+5mm] {\footnotesize \color{blue}$R_{1(A_{R_1})J_{R_1},\nu_k}^{(T_{R_1},k)}$};
	\draw (c) -- (R2) node[midway,right,xshift=+3mm,yshift=+4mm] {\footnotesize \color{blue}$R_{i(A_{R_i})J_{R_i},\nu_k}^{(T_{R_i},k)}$};
	\draw (c) -- (Ro) node[midway,below,yshift=-4mm] {\footnotesize \color{blue}$R_{\omega(A_{R_\omega})J_{R_\omega},\nu_k}^{(T_{R_\omega},k)}$};
	\draw (x) -- (F) node[midway,right] {\footnotesize \color{blue}$F_{J_F,i_k}^{[\omega+1]}$};
	\draw (F) -- (p1) node[midway,below,xshift=+5mm] {\footnotesize \color{blue}$R^{(T_{R_1})}_{1(A_{R_1})J_{R_1}}$};
	\draw (R1) -- (p1) node[midway,right] {\footnotesize \color{blue}$F_{J_F}^{[\omega]}$};
	\draw[dotted] (p1) -- (p2) node[midway,below,xshift=+5mm] {\footnotesize \color{blue}$R^{(T_{R_i})}_{i(A_{R_i})J_{R_i}}$};
	\draw (R2) -- (p2) node[midway,right,yshift=-1cm] {\footnotesize \color{blue}$F_{J_F}^{[\omega]} \cdot \prod_{\alpha=1}^{i-1} R^{(T_{R_\alpha})}_{\alpha (A_{R_\alpha})J_{R_\alpha}}$};
	\draw[dotted] (p2) -- (p3) node[midway,below,xshift=+5mm] {\footnotesize \color{blue}$R^{(T_{R_\omega})}_{\omega(A_{R_\omega})J_{R_\omega}}$};
	\draw (Ro) -- (p3) node[midway,left] {\footnotesize \color{blue}$F_{J_F}^{[\omega]} \cdot \prod_{\alpha=1}^{\omega-1} R^{(T_{R_\alpha})}_{\alpha (A_{R_\alpha})J_{R_\alpha}}$};
	\draw (p3) -- (p4) node[midway,right,xshift=+0mm] {\footnotesize \color{blue}$1$};
\end{scope}
\end{tikzpicture}
\caption{Proof of Lemma~\ref{lem:1}: The dotted edges represent paths yielding
	$\prod_{\alpha=2}^{i-1} R^{(T_{R_\alpha})}_{\alpha (A_{R_\alpha})J_{R_\alpha}}$ and $\prod_{\alpha=i+1}^\omega R^{(T_{R_\alpha})}_{\alpha (A_{R_\alpha})J_{R_\alpha}},$ respectively, by the chain rule.} \label{fig:lem1}
\end{figure}

\begin{proof}
The proof amounts to the interpretation of the vector tangent DAG of \Equation~(\ref{eqn:inc}) depicted in \Figure~\ref{fig:lem1}. Edges of the DAG of \Equation~(\ref{eqn:inc}) are labeled with the elemental derivatives wrt. the variables represented by their
source vertices of the operations represented by their target vertices, i.e.,
\begin{align*}
	F^{[\omega]}_{J_F}=F^{[\omega]}_{J_F}(\X_{i_k}) &\rightarrow  F^{[\omega+1]}_{J_F,i_k} \\
	F_{J_F}^{[\omega]} \cdot \prod_{\alpha=1}^{i-1} R^{(T_{R_\alpha})}_{\alpha (A_{R_\alpha})J_{R_\alpha}} \cdot R^{(T_{R_i})}_{i(A_{R_i})J_{R_i}} &\rightarrow \left (R^{(T_{R_i})}_{i (A_{R_i})J_{R_i}},~F_{J_F}^{[\omega]} \cdot \prod_{\alpha=1}^{i-1} R^{(T_{R_\alpha})}_{\alpha (A_{R_\alpha})J_{R_\alpha}} \right ) \\
	L_{(A_{L})J_{L}}^{(T_{L})}\inc F^{[\omega]}_{J_F} \cdot \prod_{\alpha=1}^{\omega} R_{\alpha(A_{R_\alpha})J_{R_\alpha}}^{(T_{R_\alpha})} &\rightarrow 1 \; .
\end{align*}
The input context $\dot{\bf c} \in \R^{n^{(k)}}$ yields
the unique source of the $n^{(k)}$-vector tangent DAG. Derivatives of the variables on the right-hand side of \Equation~(\ref{eqn:inc}) wrt. $\dot{\bf c}$ become labels
on the corresponding edges, i.e.
			\begin{align*}
				\X_{i_k} &\rightarrow X^{(k)}_{i_k,\nu_k} \\
				R^{(T_{R_i})}_{i (A_{R_i})J_{R_i}} &\rightarrow R^{(T_{R_i},k)}_{i(A_{R_i})J_{R_i},\nu_k} \; , \quad 1 \leq i \leq \omega \; .
			\end{align*}
The order of differentiation $k$ is appended to the list $T_{R_i}$ of orders 
			of differentiation performed in tangent mode. An empty list in $\X_{i_k}$ yields the superscript in $ X^{(k)}_{i_k,\nu_k}.$ 
The added dimension is indexed by
$\nu_k,$ which is appended to the list $J_{R_i}$ of indices of the corresponding
tensor. With
\begin{align*}
L_{(A_{L})J_{L},\nu_k}^{(T_{L},k)} &\equiv 
	\frac{d\; L_{(A_{L})J_{L}}^{(T_{L})}}{d\; \dot{\bf c}_{\nu_k}} \; , \quad 
	X^{(k)}_{i_k,\nu_k} \equiv \frac{d\; \X_{i_k}}{d\; \dot{\bf c}_{\nu_k}} \; , \quad
	R^{(T_{R_i},k)}_{i(A_{R_i})J_{R_i},\nu_k}\equiv
	\frac{d\;  R^{(T_{R_i})}_{i (A_{R_i})J_{R_i}}}{d\; \dot{\bf c}_{\nu_k}} 
\end{align*}
it follows by the chain rule that
\begin{align*}
L_{(A_{L})J_{L},\nu_k}^{(T_{L},k)} &\inc F^{[\omega+1]}_{J_F,i_k} \cdot \prod_{\alpha=1}^{\omega} R_{\alpha(A_{R_\alpha})J_{R_\alpha}}^{(T_{R_\alpha})} \cdot X^{(k)}_{i_k,\nu_k} \\
	&+F^{[\omega]}_{J_F} \cdot \prod_{\alpha=2}^{\omega} R_{\alpha(A_{R_\alpha})J_{R_\alpha}}^{(T_{R_\alpha})} \cdot R_{1(A_{R_1})J_{R_1},\nu_k}^{(T_{R_1},k)} \\
	&+\ldots \\
	&+F^{[\omega]}_{J_F} \cdot \prod_{\alpha=1}^{i-1} R_{\alpha(A_{R_\alpha})J_{R_\alpha}}^{(T_{R_\alpha})} \cdot \prod_{\alpha=i+1}^{\omega} R_{\alpha(A_{R_\alpha})J_{R_\alpha}}^{(T_{R_\alpha})} \cdot R_{i(A_{R_i})J_{R_i},\nu_k}^{(T_{R_i},k)} \\
	&+\ldots \\
	&+F^{[\omega]}_{J_F} \cdot \prod_{\alpha=1}^{\omega-1} R_{\alpha(A_{R_\alpha})J_{R_\alpha}}^{(T_{R_\alpha})} \cdot R_{\omega(A_{R_\omega})J_{R_\omega},\nu_k}^{(T_{R_\omega},k)} \; ,
\end{align*}
which simplifies to \Equation~(\ref{eqn:lem1}).
\end{proof}

\begin{lemma} \label{lem:2}
The $k$-th differentiation of \Equation~(\ref{eqn:inc}) for $1\leq \omega<k$
in vector adjoint mode yields
	\begin{equation} \label{eqn:lem2}
\begin{split}
X_{(k)\mu_k,i_k} &\inc F^{[\omega+1]}_{J_F,i_k} \cdot \prod_{\alpha=1}^\omega R_{\alpha(A_{R_\alpha})J_{R_\alpha}}^{(T_{R_\alpha})} \cdot L^{(T_L)}_{(A_L,k)\mu_k,J_L} \\
R^{(T_{R_\beta})}_{\beta(A_{R_\beta},k)\mu_k,J_{R_\beta}} &\inc F^{[\omega]}_{J_F}\cdot  \prod_{\beta\neq \alpha=1}^\omega R_{\alpha(A_{R_\alpha})J_{R_\alpha}}^{(T_{R_\alpha})} \cdot L^{(T_L)}_{(A_L,k)\mu_k,J_L} \; ,~\beta=1,\ldots,\omega \; .
\end{split}
\end{equation}
$X_{(k)\mu_k,i_k}=0$ and
$R^{(T_{R_\beta})}_{\beta(A_{R_\beta},k)\mu_k,J_{R_\beta}}=0$ 
initially.
\end{lemma}

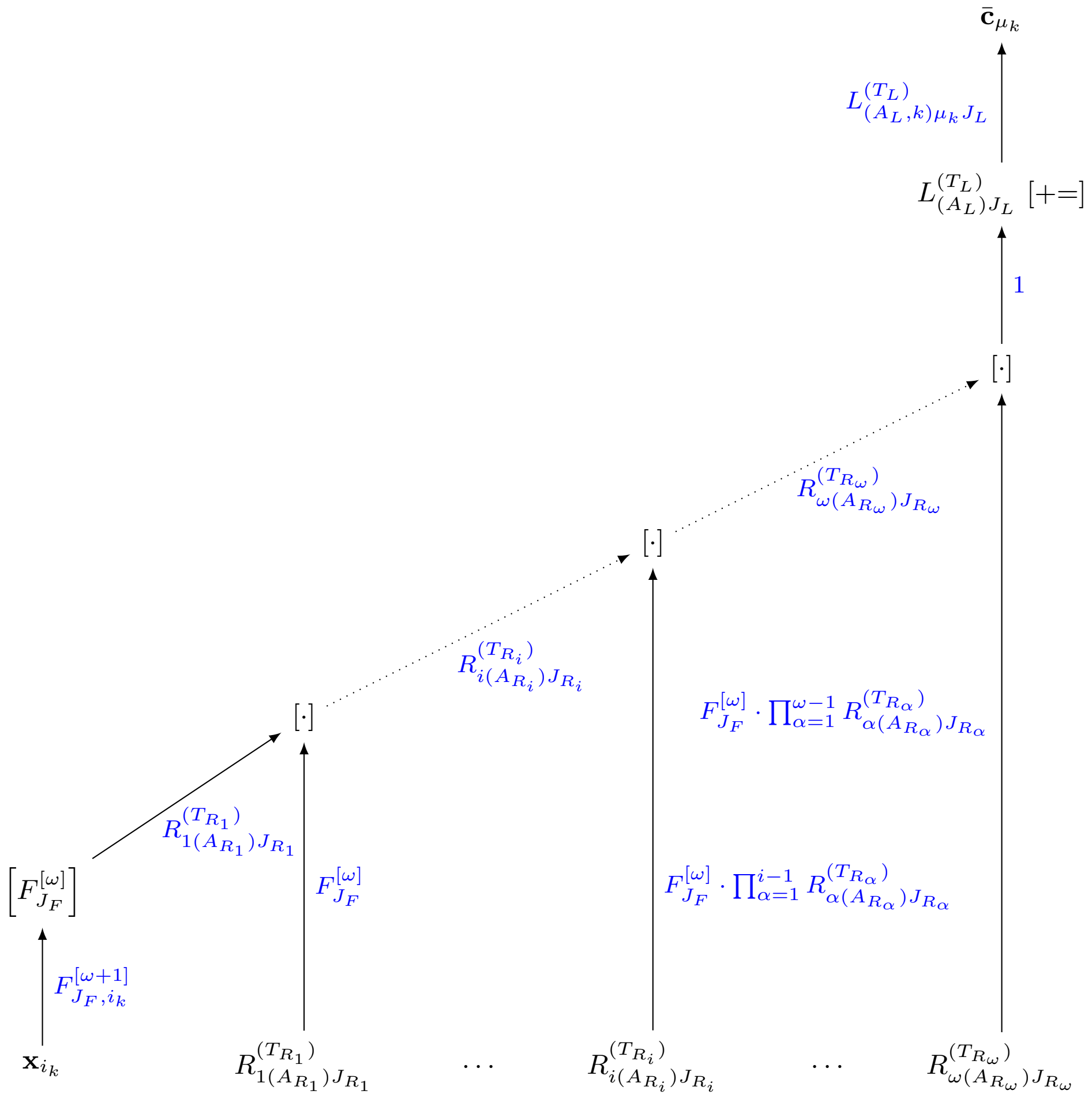
\begin{figure}
\begin{tikzpicture}[scale=1,transform shape]
\begin{pgfscope}
\node (d1) at (5,2) {\small $\ldots$};
\node (d2) at (9,2) {\small $\ldots$};
\node (x) at (0,2) {\small $\X_{i_k}$};
\node (F) at (0,4) {\small $\left [F^{[\omega]}_{J_F}\right ]$};
\node (R1) at (3,2) {\small $R^{(T_{R_1})}_{1(A_{R_1})J_{R_1}}$};
\node (R2) at (7,2) {\small $R^{(T_{R_i})}_{i(A_{R_i})J_{R_i}}$};
\node (Ro) at (11,2) {\small $R^{(T_{R_\omega})}_{\omega(A_{R_\omega})J_{R_\omega}}$};
\node (p1) at (3,6) {\small $[\cdot]$};
\node (p2) at (7,8) {\small $[\cdot]$};
\node (p3) at (11,10) {\small $[\cdot]$};
\node (p4) at (11,12) {\small $L_{(A_{L})J_{L}}^{(T_{L})}~[\inc]$};
	\node (c) at (11,14) {\small $\bar{\bf c}_{\mu_k}$};
\end{pgfscope}
\begin{scope}[-latex]
	\draw (x) -- (F) node[midway,right] {\footnotesize \color{blue}$F_{J_F,i_k}^{[\omega+1]}$};
	\draw (F) -- (p1) node[midway,below,xshift=+5mm] {\footnotesize \color{blue}$R^{(T_{R_1})}_{1(A_{R_1})J_{R_1}}$};
	\draw (R1) -- (p1) node[midway,right] {\footnotesize \color{blue}$F_{J_F}^{[\omega]}$};
	\draw[dotted] (p1) -- (p2) node[midway,below,xshift=+5mm] {\footnotesize \color{blue}$R^{(T_{R_i})}_{i(A_{R_i})J_{R_i}}$};
	\draw (R2) -- (p2) node[midway,right,yshift=-1cm] {\footnotesize \color{blue}$F_{J_F}^{[\omega]} \cdot \prod_{\alpha=1}^{i-1} R^{(T_{R_\alpha})}_{\alpha (A_{R_\alpha})J_{R_\alpha}}$};
	\draw[dotted] (p2) -- (p3) node[midway,below,xshift=+5mm] {\footnotesize \color{blue}$R^{(T_{R_\omega})}_{\omega(A_{R_\omega})J_{R_\omega}}$};
	\draw (Ro) -- (p3) node[midway,left] {\footnotesize \color{blue}$F_{J_F}^{[\omega]} \cdot \prod_{\alpha=1}^{\omega-1} R^{(T_{R_\alpha})}_{\alpha (A_{R_\alpha})J_{R_\alpha}}$};
	\draw (p3) -- (p4) node[midway,right,xshift=+0mm] {\footnotesize \color{blue}$1$};
	\draw (p4) -- (c) node[midway,left,xshift=+0mm] {\footnotesize \color{blue}$L_{(A_{L},k)\mu_k J_{L}}^{(T_{L})} $};
\end{scope}
\end{tikzpicture}
\caption{Proof of Lemma~\ref{lem:2}} \label{fig:lem2}
\end{figure}

\begin{proof}
The proof amounts to the interpretation of the vector adjoint DAG of 
\Equation~(\ref{eqn:inc}) depicted in \Figure~\ref{fig:lem2}. Edges of the DAG of 
\Equation~(\ref{eqn:inc}) carry the labels described in the proof of Lemma~\ref{lem:1}.
With
$$
L_{(A_{L},k)\mu_k,J_{L}}^{(T_{L})} \equiv 
	\frac{d\; \bar{\bf c}_{\mu_k}}{d\; L_{(A_{L})J_{L}}^{(T_{L})}}\; , \quad 
X_{(k)\mu_k,i_k} \equiv
	\frac{d\; \bar{\bf c}_{\mu_k}}{d\; \X_{i_k}}\; , \quad 
	R^{(T_{R_i})}_{i(A_{R_i},k)\mu_k,J_{R_i}} \equiv
	\frac{d\; \bar{\bf c}_{\mu_k}}{d\;  R^{(T_{R_i})}_{i(A_{R_i})J_{R_i}}}
$$
it follows by the chain rule that
\begin{align*}
X_{(k)\mu_k,i_k} &\inc F^{[\omega+1]}_{J_F,i_k} \cdot \prod_{\alpha=1}^\omega R_{\alpha(A_{R_\alpha})J_{R_\alpha}}^{(T_{R_\alpha})} \cdot L^{(T_L)}_{(A_L,k)\mu_k,J_L} \\
R^{(T_{R_1})}_{1(A_{R_1},k)\mu_k,J_{R_1}}&\inc
F^{[\omega]}_{J_F} \cdot \prod_{\alpha=2}^{\omega} R_{\alpha(A_{R_\alpha})J_{R_\alpha}}^{(T_{R_\alpha})} \cdot L_{(A_{L},k)\mu_k,J_{L}}^{(T_{L})} \\
	&\ldots \displaybreak[0]\\
R^{(T_{R_i})}_{i(A_{R_i},k)\mu_k,J_{R_i}}&\inc
	F^{[\omega]}_{J_F} \cdot \prod_{\alpha=1}^{i-1} R_{\alpha(A_{R_\alpha})J_{R_\alpha}}^{(T_{R_\alpha})} \cdot \prod_{\alpha=i+1}^{\omega} R_{\alpha(A_{R_\alpha})J_{R_\alpha}}^{(T_{R_\alpha})} \cdot L_{(A_{L},k)\mu_k,J_{L}}^{(T_{L})} \\
	&\ldots \displaybreak[0]\\
R^{(T_{R_\omega})}_{\omega(A_{R_\omega},k)\mu_k,J_{R_\omega}}&\inc
	F^{[\omega]}_{J_F} \cdot \prod_{\alpha=1}^{\omega-1} R_{\alpha(A_{R_\alpha})J_{R_\alpha}}^{(T_{R_\alpha})} \cdot L_{(A_{L},k)\mu_k,J_{L}}^{(T_{L})}  \; ,
\end{align*}
which simplifies to \Equation~(\ref{eqn:lem2}).
\end{proof}
Both rewrite rules preserve the structure of the derivative expressions defined by \Equation~(\ref{eqn:inc}). Consequently, this class of expressions is closed 
under the application of tangent and adjoint AD.
\begin{theorem}
For any sufficiently smooth differentiable program $F$,
the derivative contributions of all derivative models
obtained by arbitrary finite sequences of applications
of tangent and adjoint AD can be represented as sequences
of incremental assignments as in \Equation~(\ref{eqn:inc}).
\end{theorem}
\begin{proof}
The proof follows immediately by induction over the order of differentiation 
using the first-order models as the induction basis and {\sc Lemmas}~\ref{lem:1} and \ref{lem:2} as the induction step.
\end{proof}

The formula generator produces expressions for vector modes applied at every 
order. 
Implementations for the accumulation of full derivative tensors should avoid 
vector modes under adjoint mode due to
redundant computational overhead generated by inner products over
shared dimensions of seed tensors.

\section{Software} \label{sec:4}

A reference implementation of the \LaTeX\ Formula Generator can be found 
alongside the prototype AD library {\tt ad.h} 
at
\begin{center}
	\tt
	https://github.com/un110076/nestedad~.
\end{center}
This repository also contains the source code of all examples referred to
in this article. 

All results reported in this article can be reproduced.
The equations obtained in vector tangent of vector adjoint of vector tangent of vector adjoint (VTVAVTVA) mode
are shown in Appendix~\ref{app:4}. Formulas for derivative models of up to eighth order can be created before their size exceeds certain limits set by the 
\LaTeX\ processor.
Extending these limits to higher orders is the subject of ongoing 
efforts.

\section{Summary and Conclusion} \label{sec:5}

Recursive nesting of tangent and adjoint types provided by operator-overloading tools for AD yields a number of combinations of tangents and adjoints that grows exponentially with the order of differentiation.
Source transformation at various levels of the programming
language hierarchy yields a similar effect. The underlying mathematics 
follows immediately from the chain rule. The resulting notational complexity
requires careful formalization as proposed in this article. The purely
algebraic perspective is complemented by intuitive graphical illustrations as
well as by software supporting the reproduction of all results.

Nested AD has been an important topic taught as part of both introductory 
and advanced courses on AD at RWTH Aachen University for several years. A
solid understanding of this material facilitates more effective use of AD software tools in numerical simulations of practical relevance. 
Admittedly, full derivative tensors of order two or higher of entire 
applications are rarely accumulated in practice due to prohibitive 
computational cost. Nevertheless, carefully 
selected higher-order tangents and/or adjoints are known to have the potential 
to improve the quality and/or performance of numerical methods.
Nested AD provides part of the corresponding algorithmic foundations.

\newpage

\appendix

\section{Second-Order AD} \label{app:2}

\subsection{STST Mode} \label{app:2.1}

\begin{lstlisting}[caption=Hessian Tensor in STST Mode, label=lst:stst]
#include "F.h"
#include "ad_types.h"

template<typename T>
void F_xx(const X_t<T>& x_values, Y_XX_t<T>& y_xx) {
  // activate x and y
  X_t<T_t<T_t<T>>> x; Y_t<T_t<T_t<T>>> y;

  // set x
  for (int i=0;i<n;++i) {
    x(i).value().value()=x_values(i);
  }

  for (int n1=0;n1<n;++n1) {

    // set X^{(1)}
    x(n1).tangent().value()=1;

    for (int n2=0;n2<=n1;++n2) {

      // set X^{(2)}
      x(n2).value().tangent()=1;

      // run overloaded F
      F(x,y);

      // extract Hessian from Y^{(1,2)}
      for (int j=0;j<m;++j) {
        y_xx(j)(n1)(n2)=y_xx(j)(n2)(n1)=y(j).tangent().tangent();
      }

      // reset X^{(2)}
      x(n2).value().tangent()=0;
    }

    // reset X^{(1)}
    x(n1).tangent().value()=0;
  }
}	
\end{lstlisting}

\subsection{VTVA Mode} \label{app:2.2}

\begin{lstlisting}[caption=Hessian Tensor in VTVA Mode, label=lst:vtva]
#include "F.h"
#include "ad_types.h"

template<typename T>
void F_xx(const X_t<T>& x_values, Y_XX_t<T>& y_xx) {
  // activate x and y
  X_t<A_t<T_t<T,n>,m>> x; Y_t<A_t<T_t<T,n>,m>> y;

  for (int i=0;i<n;++i) {

    // set x
    x(i).value()=x_values(i);

    // set X^{(2)}
    x(i).value().tangent(i)=1;

    // register x with A_t<T_t<T,n>,m>::tape
    x(i).register_input(); 
  }

  // run overloaded F
  F(x,y);

  // allocate vector of adjoints of A_t<T_t<T,n>,m>::tape
  A_t<T_t<T,n>,m>::tape::init_adjoints();

  // set Y_{(1)}
  for (int m1=0;m1<m;++m1) 
    y(m1).adjoint(m1).value()=1;

  // interpret A_t<T_t<T,n>,m>::tape
  A_t<T_t<T,n>,m>::tape::interpret();

  // extract Hessian from X_{(1)}^{(2)}
  for (int m1=0;m1<m;++m1) 
    for (int i1=0;i1<n;++i1) 
      for (int n2=0;n2<n;++n2) 
        y_xx(m1)(i1)(n2)=x(i1).adjoint(m1).tangent(n2);
}	
\end{lstlisting}

\subsection{VAST Mode} \label{app:2.3}
\begin{lstlisting}[caption=Hessian Tensor in VAST Mode, label=lst:vast]
#include "F.h"
#include "ad_types.h"

template<typename T>
void F_xx(const X_t<T>& x_values, Y_XX_t<T>& y_xx) {
  for (int n1=0;n1<n;++n1) {

    // activate x and y
    X_t<T_t<A_t<T,m>>> x; Y_t<T_t<A_t<T,m>>> y;

    for (int i=0;i<n;++i) {

      // set x
      x(i).value()=x_values(i);

      // register x with tape
      x(i).value().register_input();
    }

    // set X^{(1)}
    x(n1).tangent().value()=1;

    // run overloaded F
    F(x,y);

    // allocate vector of adjoints 
    A_t<T,m>::tape::init_adjoints();

    // set Y^{(1)}_{(2)} 
    for (int m2=0;m2<m;++m2)
      y(m2).tangent().adjoint(m2)=1;

    // interpret tape
    A_t<T,m>::tape::interpret();

    // extract (m x n)-slice of the Hessian from X_{(2)}
    for (int m2=0;m2<m;++m2)
      for (int i2=0;i2<n;++i2)
        y_xx(m2)(n1)(i2)=x(i2).value().adjoint(m2);

    // reset tape for next n1
    A_t<T,m>::tape::reset();
  }
}	
\end{lstlisting}

\subsection{VASA Mode} \label{app:2.4}
\begin{lstlisting}[caption=Hessian Tensor in VASA Mode, label=lst:vasa]
#include "F.h"
#include "ad_types.h"

template<typename T>
void F_xx(const X_t<T>& x_values, Y_XX_t<T>& y_xx) {
  for (int m1=0;m1<m;++m1) {

    // activate x and y
    X_t<A_t<A_t<T,n>>> x; Y_t<A_t<A_t<T,n>>> y;

    for (int i=0;i<n;++i) {

      // set x
      x(i).value().value()=x_values(i);

      // register x with inner tape
      x(i).value().register_input(); 

      // register x with outer tape
      x(i).register_input(); 
    }

    // run overloaded F
    F(x,y);

    // allocate vector of adjoints for outer tape
    A_t<A_t<T,n>>::tape::init_adjoints();

    // set Y_{(1)}
    y(m1).adjoint().value()=1;

    // interpret outer tape
    A_t<A_t<T,n>>::tape::interpret();

    // allocate vector of adjoints for inner tape
    A_t<T,n>::tape::init_adjoints();

    // set X_{(1,2)}
    for (int m2=0;m2<n;++m2) 
      x(m2).adjoint().adjoint(m2)=1;

    // interpret inner tape
    A_t<T,n>::tape::interpret();

    // extract (n x n)-slice of Hessian from X_{(2)}
    for (int m2=0;m2<n;++m2) 
      for (int i2=0;i2<n;++i2) 
        y_xx(m1)(m2)(i2)=x(m2).value().adjoint(i2);

    // reset both tapes for next m1
    A_t<A_t<T,n>>::tape::reset();
    A_t<T,n>::tape::reset();
  }
}	
\end{lstlisting}

\section{Case Study in Fourth-Order AD} \label{app:4}

\begin{align*}
\intertext{Vector Adjoint}
   \mathbf{y}_j &= F(\mathbf{x}_i) \\[1em]
   {X_{(1) \mu_{1},i_{1}}^{}} & {=} \ F_{j,i_{1}}^{[1]}\cdot Y_{(1) \mu_{1},j}^{} \\[1em]
\intertext{Vector Tangent of Vector Adjoint}
   {Y_{j,\nu_{2}}^{(2)}} & {=} \ F_{j,i_{2}}^{[1]}\cdot X_{i_{2},\nu_{2}}^{(2)} \\[1em]
   {X_{(1) \mu_{1},i_{1},\nu_{2}}^{(2)}} & {=} \ F_{j,i_{1},i_{2}}^{[2]}\cdot Y_{(1) \mu_{1},j}^{}\cdot X_{i_{2},\nu_{2}}^{(2)} + F_{j,i_{1}}^{[1]}\cdot Y_{(1) \mu_{1},j,\nu_{2}}^{(2)} \\[1em]
\intertext{Vector Adjoint of Vector Tangent of Vector Adjoint}
   {Y_{(1,3) \mu_{3},\mu_{1},j}^{}} & {=} \ F_{j,i_{1}}^{[1]}\cdot X_{(1,3) \mu_{3},\mu_{1},i_{1}}^{} + F_{j,i_{1},i_{2}}^{[2]}\cdot X_{i_{2},\nu_{2}}^{(2)}\cdot X_{(1,3) \mu_{3},\mu_{1},i_{1},\nu_{2}}^{(2)} \\[1em]
   {X_{(3) \mu_{3},i_{2},\nu_{2}}^{(2)}} & {=} \ F_{j,i_{2}}^{[1]}\cdot Y_{(3) \mu_{3},j,\nu_{2}}^{(2)} + F_{j,i_{1},i_{2}}^{[2]}\cdot Y_{(1) \mu_{1},j}^{}\cdot X_{(1,3) \mu_{3},\mu_{1},i_{1},\nu_{2}}^{(2)} \\[1em]
   {Y_{(1,3) \mu_{3},\mu_{1},j,\nu_{2}}^{(2)}} & {=} \ F_{j,i_{1}}^{[1]}\cdot X_{(1,3) \mu_{3},\mu_{1},i_{1},\nu_{2}}^{(2)} \\[1em]
   {X_{(3) \mu_{3},i_{3}}^{}} & {=} \ F_{j,i_{3}}^{[1]}\cdot Y_{(3) \mu_{3},j}^{} + F_{j,i_{1},i_{3}}^{[2]}\cdot Y_{(1) \mu_{1},j}^{}\cdot X_{(1,3) \mu_{3},\mu_{1},i_{1}}^{} \\ &  \quad + F_{j,i_{2},i_{3}}^{[2]}\cdot X_{i_{2},\nu_{2}}^{(2)}\cdot Y_{(3) \mu_{3},j,\nu_{2}}^{(2)} \\ &  \quad + F_{j,i_{1},i_{2},i_{3}}^{[3]}\cdot Y_{(1) \mu_{1},j}^{}\cdot X_{i_{2},\nu_{2}}^{(2)}\cdot X_{(1,3) \mu_{3},\mu_{1},i_{1},\nu_{2}}^{(2)} \\ &  \quad + F_{j,i_{1},i_{3}}^{[2]}\cdot Y_{(1) \mu_{1},j,\nu_{2}}^{(2)}\cdot X_{(1,3) \mu_{3},\mu_{1},i_{1},\nu_{2}}^{(2)} \\[1em]
\intertext{Vector Tangent of Vector Adjoint of Vector Tangent of Vector Adjoint}
   {Y_{j,\nu_{4}}^{(4)}} & {=} \ F_{j,i_{4}}^{[1]}\cdot X_{i_{4},\nu_{4}}^{(4)} \\[1em]
   {X_{(1) \mu_{1},i_{1},\nu_{4}}^{(4)}} & {=} \ F_{j,i_{1},i_{4}}^{[2]}\cdot Y_{(1) \mu_{1},j}^{}\cdot X_{i_{4},\nu_{4}}^{(4)} + F_{j,i_{1}}^{[1]}\cdot Y_{(1) \mu_{1},j,\nu_{4}}^{(4)} \\[1em]
   {Y_{j,\nu_{2},\nu_{4}}^{(2,4)}} & {=} \ F_{j,i_{2},i_{4}}^{[2]}\cdot X_{i_{2},\nu_{2}}^{(2)}\cdot X_{i_{4},\nu_{4}}^{(4)} + F_{j,i_{2}}^{[1]}\cdot X_{i_{2},\nu_{2},\nu_{4}}^{(2,4)} \\[1em]
   {X_{(1) \mu_{1},i_{1},\nu_{2},\nu_{4}}^{(2,4)}} & {=} \ F_{j,i_{1},i_{2},i_{4}}^{[3]}\cdot Y_{(1) \mu_{1},j}^{}\cdot X_{i_{2},\nu_{2}}^{(2)}\cdot X_{i_{4},\nu_{4}}^{(4)} \\ &\quad + F_{j,i_{1},i_{2}}^{[2]}\cdot X_{i_{2},\nu_{2}}^{(2)}\cdot Y_{(1) \mu_{1},j,\nu_{4}}^{(4)} \\ &  \quad + F_{j,i_{1},i_{2}}^{[2]}\cdot Y_{(1) \mu_{1},j}^{}\cdot X_{i_{2},\nu_{2},\nu_{4}}^{(2,4)} \\ &  \quad + F_{j,i_{1},i_{4}}^{[2]}\cdot Y_{(1) \mu_{1},j,\nu_{2}}^{(2)}\cdot X_{i_{4},\nu_{4}}^{(4)} \\ &  \quad + F_{j,i_{1}}^{[1]}\cdot Y_{(1) \mu_{1},j,\nu_{2},\nu_{4}}^{(2,4)} \\[1em]
   {Y_{(1,3) \mu_{3},\mu_{1},j,\nu_{4}}^{(4)}} & {=} \ F_{j,i_{1},i_{4}}^{[2]}\cdot X_{(1,3) \mu_{3},\mu_{1},i_{1}}^{}\cdot X_{i_{4},\nu_{4}}^{(4)} \\ &  \quad + F_{j,i_{1}}^{[1]}\cdot X_{(1,3) \mu_{3},\mu_{1},i_{1},\nu_{4}}^{(4)} \\ &  \quad + F_{j,i_{1},i_{2},i_{4}}^{[3]}\cdot X_{i_{2},\nu_{2}}^{(2)}\cdot X_{(1,3) \mu_{3},\mu_{1},i_{1},\nu_{2}}^{(2)}\cdot X_{i_{4},\nu_{4}}^{(4)} \\ &  \quad + F_{j,i_{1},i_{2}}^{[2]}\cdot X_{(1,3) \mu_{3},\mu_{1},i_{1},\nu_{2}}^{(2)}\cdot X_{i_{2},\nu_{2},\nu_{4}}^{(2,4)} \\ &  \quad + F_{j,i_{1},i_{2}}^{[2]}\cdot X_{i_{2},\nu_{2}}^{(2)}\cdot X_{(1,3) \mu_{3},\mu_{1},i_{1},\nu_{2},\nu_{4}}^{(2,4)} \\[1em]
   {X_{(3) \mu_{3},i_{2},\nu_{2},\nu_{4}}^{(2,4)}} & {=} \ F_{j,i_{2},i_{4}}^{[2]}\cdot Y_{(3) \mu_{3},j,\nu_{2}}^{(2)}\cdot X_{i_{4},\nu_{4}}^{(4)} \\ &  \quad + F_{j,i_{2}}^{[1]}\cdot Y_{(3) \mu_{3},j,\nu_{2},\nu_{4}}^{(2,4)} \\ &  \quad + F_{j,i_{1},i_{2},i_{4}}^{[3]}\cdot Y_{(1) \mu_{1},j}^{}\cdot X_{(1,3) \mu_{3},\mu_{1},i_{1},\nu_{2}}^{(2)}\cdot X_{i_{4},\nu_{4}}^{(4)} \\ &  \quad + F_{j,i_{1},i_{2}}^{[2]}\cdot X_{(1,3) \mu_{3},\mu_{1},i_{1},\nu_{2}}^{(2)}\cdot Y_{(1) \mu_{1},j,\nu_{4}}^{(4)} \\ &  \quad + F_{j,i_{1},i_{2}}^{[2]}\cdot Y_{(1) \mu_{1},j}^{}\cdot X_{(1,3) \mu_{3},\mu_{1},i_{1},\nu_{2},\nu_{4}}^{(2,4)} \\[1em]
   {Y_{(1,3) \mu_{3},\mu_{1},j,\nu_{2},\nu_{4}}^{(2,4)}} & {=} \ F_{j,i_{1},i_{4}}^{[2]}\cdot X_{(1,3) \mu_{3},\mu_{1},i_{1},\nu_{2}}^{(2)}\cdot X_{i_{4},\nu_{4}}^{(4)} + F_{j,i_{1}}^{[1]}\cdot X_{(1,3) \mu_{3},\mu_{1},i_{1},\nu_{2},\nu_{4}}^{(2,4)} \\[1em]
   {X_{(3) \mu_{3},i_{3},\nu_{4}}^{(4)}} & {=} \ F_{j,i_{3},i_{4}}^{[2]}\cdot Y_{(3) \mu_{3},j}^{}\cdot X_{i_{4},\nu_{4}}^{(4)} \\ &  \quad + F_{j,i_{3}}^{[1]}\cdot Y_{(3) \mu_{3},j,\nu_{4}}^{(4)} \\ &  \quad + F_{j,i_{1},i_{3},i_{4}}^{[3]}\cdot Y_{(1) \mu_{1},j}^{}\cdot X_{(1,3) \mu_{3},\mu_{1},i_{1}}^{}\cdot X_{i_{4},\nu_{4}}^{(4)} \\ &  \quad + F_{j,i_{1},i_{3}}^{[2]}\cdot X_{(1,3) \mu_{3},\mu_{1},i_{1}}^{}\cdot Y_{(1) \mu_{1},j,\nu_{4}}^{(4)} \\ &  \quad + F_{j,i_{1},i_{3}}^{[2]}\cdot Y_{(1) \mu_{1},j}^{}\cdot X_{(1,3) \mu_{3},\mu_{1},i_{1},\nu_{4}}^{(4)} \\ &  \quad + F_{j,i_{2},i_{3},i_{4}}^{[3]}\cdot X_{i_{2},\nu_{2}}^{(2)}\cdot Y_{(3) \mu_{3},j,\nu_{2}}^{(2)}\cdot X_{i_{4},\nu_{4}}^{(4)} \\ &  \quad + F_{j,i_{2},i_{3}}^{[2]}\cdot Y_{(3) \mu_{3},j,\nu_{2}}^{(2)}\cdot X_{i_{2},\nu_{2},\nu_{4}}^{(2,4)} \\ &  \quad + F_{j,i_{2},i_{3}}^{[2]}\cdot X_{i_{2},\nu_{2}}^{(2)}\cdot Y_{(3) \mu_{3},j,\nu_{2},\nu_{4}}^{(2,4)} \\ &  \quad + F_{j,i_{1},i_{2},i_{3},i_{4}}^{[4]}\cdot Y_{(1) \mu_{1},j}^{}\cdot X_{i_{2},\nu_{2}}^{(2)}\cdot X_{(1,3) \mu_{3},\mu_{1},i_{1},\nu_{2}}^{(2)}\cdot X_{i_{4},\nu_{4}}^{(4)} \\ &  \quad + F_{j,i_{1},i_{2},i_{3}}^{[3]}\cdot X_{i_{2},\nu_{2}}^{(2)}\cdot X_{(1,3) \mu_{3},\mu_{1},i_{1},\nu_{2}}^{(2)}\cdot Y_{(1) \mu_{1},j,\nu_{4}}^{(4)} \\ &  \quad + F_{j,i_{1},i_{2},i_{3}}^{[3]}\cdot Y_{(1) \mu_{1},j}^{}\cdot X_{(1,3) \mu_{3},\mu_{1},i_{1},\nu_{2}}^{(2)}\cdot X_{i_{2},\nu_{2},\nu_{4}}^{(2,4)} \\ &  \quad + F_{j,i_{1},i_{2},i_{3}}^{[3]}\cdot Y_{(1) \mu_{1},j}^{}\cdot X_{i_{2},\nu_{2}}^{(2)}\cdot X_{(1,3) \mu_{3},\mu_{1},i_{1},\nu_{2},\nu_{4}}^{(2,4)} \\ &  \quad + F_{j,i_{1},i_{3},i_{4}}^{[3]}\cdot Y_{(1) \mu_{1},j,\nu_{2}}^{(2)}\cdot X_{(1,3) \mu_{3},\mu_{1},i_{1},\nu_{2}}^{(2)}\cdot X_{i_{4},\nu_{4}}^{(4)} \\ &  \quad + F_{j,i_{1},i_{3}}^{[2]}\cdot X_{(1,3) \mu_{3},\mu_{1},i_{1},\nu_{2}}^{(2)}\cdot Y_{(1) \mu_{1},j,\nu_{2},\nu_{4}}^{(2,4)} \\ &  \quad + F_{j,i_{1},i_{3}}^{[2]}\cdot Y_{(1) \mu_{1},j,\nu_{2}}^{(2)}\cdot X_{(1,3) \mu_{3},\mu_{1},i_{1},\nu_{2},\nu_{4}}^{(2,4)} \\[1em]
\end{align*}

Elimination of the redundant dimensions indexed by $\mu_{1}$ and 
$\nu_{2}$
yields the preferable vector tangent of vector adjoint of scalar tangent 
of scalar adjoint (VTVASTSA) mode. The fourth-order term 
becomes equal to
$$
X_{(3) \mu_{3},i_{3},\nu_{4}}^{(4)} = \ldots + F_{j,i_{1},i_{2},i_{3},i_{4}}^{[4]}\cdot \Y_{(1) \cancel{\mu_{1}},j}\cdot \X_{i_{2},\cancel{\nu_{2}}}^{(2)}\cdot X_{(1,3) \mu_{3},\cancel{\mu_{1}},i_{1},\cancel{\nu_{2}}}^{(2)}\cdot X_{i_{4},\nu_{4}}^{(4)} + \ldots \; .
$$
An implementation with {\tt ad.h} is shown in Listing~\ref{lst:vtvastsa}.
The desirable exploitation of symmetry requires 
scalar tangent of scalar adjoint of scalar tangent 
of scalar adjoint mode
$$
\X_{(3) i_{3}}^{(4)} = \ldots + F_{j,i_{1},i_{2},i_{3},i_{4}}^{[4]}\cdot \Y_{(1) j}\cdot \X_{i_{2}}^{(2)}\cdot \X_{(1,3) i_{1}}^{(2)} \cdot \X_{i_{4}}^{(4)} + \ldots \; ,
$$
yielding the driver in Listing~\ref{lst:stsastsa}.


%
%
%
%

\subsection{Driver for VTVASTSA Mode}

VTVASTSA mode
avoids redundant vectorization while lacking exploitation of 
symmetry.

\begin{lstlisting}[caption=Fourth Derivative Tensor in VTVASTSA Mode, label=lst:vtvastsa]
#include "F.h"
#include "ad.h"
#include "ad_types.h"

template<typename T> 
void F_xxxx(const X_t<T>& x_values, Y_XXXX_t<T>& y_xxxx) {
  for (int m1=0;m1<m;++m1) {
    for (int n2=0;n2<n;++n2) {
      // activate x and y
      X_t<A_t<T_t<A_t<T_t<T,n>,n>>>> x;
      Y_t<A_t<T_t<A_t<T_t<T,n>,n>>>> y;

      // set x and register inputs for adjoints 
      for (int i=0;i<n;++i) {
        x(i).value().value().value().value()=x_values(i);
        x(i).register_input();
        x(i).value().value().register_input();
      } 

      // set inner tangent directions
      for (int n4=0;n4<n;++n4) 
        x(n4).value().value().value().tangent(n4)=1;

      // set outer tangent direction
      x(n2).value().tangent().value().value()=1;
      
      // run overloaded F
      F(x,y);

      // first reverse sweep
      A_t<T_t<A_t<T_t<T,n>,n>>>::tape::init_adjoints();

      // set outer adjoint direction
      y(m1).adjoint().value().value()=1;

      // interpret outer tape
      A_t<T_t<A_t<T_t<T,n>,n>>>::tape::interpret();

      // second reverse sweep
      A_t<T_t<T,n>,n>::tape::init_adjoints();

      // set inner adjoint directions
      for (int m3=0;m3<n;++m3) 
        x(m3).adjoint().tangent().adjoint(m3)=1;

      // interpret inner tape
      A_t<T_t<T,n>,n>::tape::interpret();

      // extract fourth derivatives
      for (int i1=0;i1<n;++i1) 
        for (int m3=0;m3<n;++m3) 
          for (int n4=0;n4<n;++n4) 
            y_xxxx(m1)(i1)(n2)(m3)(n4)
              =x(i1).value().value().adjoint(m3).tangent(n4);

      // reset both tapes for the next recording
      A_t<T_t<T,n>,n>::tape::reset();
      A_t<T_t<A_t<T_t<T,n>,n>>>::tape::reset();
    } 
  } 
}
\end{lstlisting}

\subsection{Driver for STSASTSA Mode}

STSASTSA mode
enables exploitation of symmetry along the three trailing dimensions of $F^{[4]}.$

\begin{lstlisting}[caption=Fourth Derivative Tensor in STSASTSA Mode, label=lst:stsastsa]
#include "F.h"
#include "ad.h"
#include "ad_types.h"

template<typename T> 
void F_xxxx(const X_t<T>& x_values, Y_XXXX_t<T>& y_xxxx) {
  for (int m1=0;m1<m;++m1) {
    for (int n2=0;n2<n;++n2) {
      for (int m3=0;m3<=n2;++m3) {
        for (int n4=0;n4<=m3;++n4) {

          // activate x and y
          X_t<A_t<T_t<A_t<T_t<T>>>>> x;
          Y_t<A_t<T_t<A_t<T_t<T>>>>> y;

          // set x and register inputs for adjoints 
          for (int i=0;i<n;++i) {
            x(i).value().value().value().value()=x_values(i);
            x(i).register_input();
            x(i).value().value().register_input();
          } 

          // set inner tangent directions
          x(n4).value().value().value().tangent()=1;

          // set outer tangent direction
          x(n2).value().tangent().value().value()=1;
      
          // run overloaded F
          F(x,y);

          // first reverse sweep
          A_t<T_t<A_t<T_t<T>>>>::tape::init_adjoints();

          // set outer adjoint direction
          y(m1).adjoint().value().value()=1;

          // interpret outer tape
          A_t<T_t<A_t<T_t<T>>>>::tape::interpret();

          // second reverse sweep
          A_t<T_t<T>>::tape::init_adjoints();

          // set inner adjoint direction
          x(m3).adjoint().tangent().adjoint()=1;

          // interpret inner tape
          A_t<T_t<T>>::tape::interpret();

          // extract fourth derivatives
          for (int i1=0;i1<n;++i1) 
            y_xxxx(m1)(i1)(n2)(m3)(n4)=
            y_xxxx(m1)(i1)(n2)(n4)(m3)=
            y_xxxx(m1)(i1)(m3)(n2)(n4)=
            y_xxxx(m1)(i1)(m3)(n4)(n2)=
            y_xxxx(m1)(i1)(n4)(n2)(m3)=
            y_xxxx(m1)(i1)(n4)(m3)(n2)=
              x(i1).value().value().adjoint().tangent();

          // reset both tapes for the next recording
          A_t<T_t<T>>::tape::reset();
          A_t<T_t<A_t<T_t<T>>>>::tape::reset();
        }
      }    
    } 
  } 
}
\end{lstlisting}

\end{document}